\documentclass[twocolumn,superscriptaddress,aps,floatfix,preprintnumbers,amsmath,amssymb,prl,footinbib,10pt]{revtex4-2}
\usepackage[titletoc,toc,title]{appendix}
\usepackage[english]{babel}
\usepackage[hidelinks]{hyperref}
\usepackage[normalem]{ulem}
\usepackage{adjustbox}
\usepackage{amsfonts,amsmath,amssymb}
\usepackage{bm}
\usepackage{enumitem}
\usepackage{epsfig}
\usepackage{cancel}
\usepackage{centernot}
\usepackage{color}
\usepackage{comment}
\usepackage{contour}
\usepackage{flushend}
\usepackage{footmisc}
\usepackage{graphics}
\usepackage{graphicx}
\usepackage{mathrsfs}
\usepackage{mdframed}
\usepackage[normalem]{ulem}
\usepackage{pifont}
\usepackage{relsize}
\usepackage{shadowtext}
\usepackage{slashed}
\usepackage{soul}
\usepackage{subfigure}
\usepackage{tcolorbox}
\usepackage{textgreek}
\usepackage{titlesec}
\usepackage{titletoc}
\usepackage{verbatim}
\usepackage{xcolor}
\usepackage{xfrac}
\contourlength{0.2em}
\usepackage{orcidlink}
\usepackage{ragged2e} 

\definecolor{zima_blue}{HTML}{1393C1}
\hypersetup{setpagesize=false,bookmarksnumbered=true,bookmarksopen=true,colorlinks=true,linkcolor=zima_blue,urlcolor=zima_blue,citecolor=zima_blue,linktocpage=false}

\newcommand{\be}{\begin{equation}}
\newcommand{\ee}{\end{equation}}
\newcommand{\td}{{\rm d}}
\newcommand{\Hcal}{\mathcal{H}}
\newcommand{\Hrh}{\Hcal_{\rm R}}
\newcommand{\knl}{k_{\rm NL}}
\newcommand{\kc}{k_{\rm c}}
\newcommand{\Ogw}{\Omega_{\rm GW}}
\newcommand{\krh}{k_{\rm R}}

\newcommand{\AR}{\mathcal{A}_{\mathcal{R}}}
\newcommand{\cH}{\mathcal{H}}          % conformal Hubble parameter
\newcommand{\cR}{\mathcal{R}}          % curvature perturbation

\begin{document}

\title{Gravitational Waves from an Early Matter Era: Into the Nonlinear Regime}

\author{Guillem Dom\`enech}
\email{guillem.domenech@itp.uni-hannover.de}
\affiliation{Institute for Theoretical Physics, Leibniz University Hannover, Appelstra{\ss}e 2, 30167 Hannover, Germany}
\affiliation{Max Planck Institute for Gravitational Physics (Albert Einstein Institute), 30167 Hannover, Germany}
\author{Nicholas Leister}
\email{nleister@uni-mainz.de}
\affiliation{PRISMA$^{++}$ Cluster of Excellence $\&$ Mainz Institute for Theoretical Physics, Johannes Gutenberg University, 55099 Mainz, Germany}

\begin{abstract}
An early matter-dominated era can produce abundant gravitational waves, especially once perturbations turn nonlinear. Existing estimates, from scalar-induced waves, the Zel'dovich approximation, and N-body simulations, are treated separately. We show they are the same source in different regimes: the spectrum is continuous and scales universally with amplitude at the nonlinear scale. Depending on the primordial spectrum, the first free-fall plunge or infall onto new halos dominates the nonlinear signal, explaining the slopes from simulations. Our work sets a benchmark for robust predictions.
\end{abstract}

\preprint{MITP-26-070}

\maketitle

\textit{\textbf{Introduction.}} Gravitational waves (GWs) are one of the few probes of the Universe before Big Bang nucleosynthesis (BBN), an epoch whose expansion history is essentially unconstrained \cite{Allahverdi:2020bys}. We do know, however, that cosmic inflation \cite{Starobinsky:1979ty,Sato:1981qmu,Guth:1980zm,Linde:1981mu}, strongly supported by cosmic microwave background (CMB) observations \cite{Planck:2018vyg,Planck:2018jri}, must have given way to the radiation-dominated hot Big Bang, at temperatures above a few MeV \cite{Kawasaki:1999na,Kawasaki:2000en,Hannestad:2004px,Hasegawa:2019jsa}. How and when this reheating took place remain open questions.

Many extensions of the Standard Model predict an early matter-dominated (eMD) era after inflation \cite{Lozanov:2019jxc,Allahverdi:2020bys,Lozanov:2020zmy}, driven by long-lived heavy particles (potentially related to leptogenesis \cite{Buchmuller:2012wn,Chianese:2024gee,Chianese:2025mll,Murayama:2025thw}), moduli fields from string compactifications \cite{Kane:2015jia,Cicoli:2023opf}, a population of primordial black holes (PBHs) \cite{Carr:1975qj,Lidsey:2001nj,Hidalgo:2011fj}, or oscillons \cite{Copeland:1995fq,Kasuya:2002zs,Amin:2010jq,Amin:2011hj}. Imprints of an eMD era include GWs \cite{Baumann:2007zm,Assadullahi:2009nf,Alabidi:2013lya,Inomata:2019zqy,Inomata:2019ivs,Papanikolaou:2020qtd,Domenech:2020ssp,Kozaczuk:2021wcl,Pearce:2023kxp,Inomata:2025wiv,Jedamzik:2010hq,Dalianis:2020gup,Eggemeier:2022gyo,Fernandez:2023ddy,Escriva:2026blk}, PBHs \cite{Harada:2016mhb,Ballesteros:2019hus,DeLuca:2021pls,Eggemeier:2020zeg,Saito:2024hlj}, and dark-matter substructure \cite{Erickcek:2011us,Lee:2020wfn,Barenboim:2021swl,Delos:2021rqs,Ganjoo:2023fgg,Eggemeier:2021smj,Eggemeier:2023nyu}. Among these, GWs are the most robust signal, as they require only the primordial fluctuations themselves. Yet their amplitude and spectral shape in the nonlinear regime remain uncertain.

Current analytical calculations rely either on linear perturbation theory or on the Zel'dovich approximation \cite{Zeldovich:1969sb}. In the former, linear density fluctuations source GWs at second order, the so-called scalar-induced GWs (SIGWs) \cite{Tomita:1967wkp,Matarrese:1992rp,Matarrese:1997ay,Ananda:2006af,Espinosa:2018eve,Kohri:2018awv,Iovino:2025xkq} (see Ref.~\cite{Domenech:2021ztg} for a review). However, density fluctuations grow during an eMD era and eventually become nonlinear. Conservative estimates of SIGWs therefore cut the source at the nonlinear scale \cite{Assadullahi:2009nf,Alabidi:2013lya,Inomata:2019zqy,Inomata:2019ivs}. The Zel'dovich approximation follows the anisotropic collapse into pancakes, but only up to shell crossing, where the quadrupole of the collapsing region is cut \cite{Dalianis:2020gup,Dalianis:2024kjr}. Neither approach describes what happens after collapse, although GW production clearly continues.

In the nonlinear regime, halos form, virialize, and merge. Predicting the resulting GWs requires N-body simulations \cite{Eggemeier:2022gyo,Fernandez:2023ddy,Escriva:2026blk}. However, the frequency range of the simulated GW spectrum is limited by numerical resolution, and each run explores a restricted parameter space assuming a given primordial spectrum. For a scale-invariant spectrum, simulations show no clear peak yet, and the spectral slope has been fitted only so far \cite{Fernandez:2023ddy}. Moreover, the high-frequency part of the GW spectrum is not yet converged, either with resolution \cite{Fernandez:2023ddy} or with the force softening \cite{Escriva:2026blk}, for both scale-invariant and monochromatic primordial spectra. Analytical estimates are therefore needed both to interpret simulations and to extrapolate beyond them.

In this \textit{Letter}, we bridge the three approaches, show that they describe a single GW source across different regimes, and analytically explain the GW spectral amplitude and shape beyond the nonlinear scale. First, we improve SIGW estimates with a nonlinear transfer function. Second, we use the Zel'dovich estimate for the low-frequency tail from collapse. Third, beyond shell crossing, we model the dynamics as a free-fall plunge followed by infall onto newly formed halos, thereby explaining the slopes observed in the simulations \cite{Fernandez:2023ddy,Escriva:2026blk}.

We focus on monochromatic and scale-invariant primordial spectra for comparison with existing simulations \cite{Fernandez:2023ddy,Escriva:2026blk}. For the same reason, we consider only gradual transitions to the subsequent radiation-dominated era (see e.g. Refs.~\cite{Inomata:2019zqy,Inomata:2019ivs}). We discuss sudden transitions at the end. We keep derivations brief in the main text and give details in the Supplemental Material (SM).

\textit{\textbf{One source, different regimes.}} The GW equation at second order in cosmological perturbation theory reads
\begin{align}\label{eq:generalhij}
h_{ij}''+2\Hcal h_{ij}'-\Delta h_{ij}=2\big(8\pi G\,T_{ij}^{(2),\rm TT}-G_{ij}^{(2),\rm TT}\big)\,,
\end{align}
where $T_{ij}^{(2)}$ and $G_{ij}^{(2)}$ are the energy-momentum tensor and the Einstein tensor at second order, respectively. ``TT'' refers to the transverse-traceless component. In the Newtonian gauge, where $h_{ij}$ describes the observable strain \cite{Domenech:2025ccu}, $G_{ij}^{(2),\rm TT}=-2\left(\partial_i\Phi\,\partial_j\Phi\right)^{\rm TT}$ and, for a pressureless perfect fluid, $T_{ij}^{(2)}=a^2\rho v_iv_j$. $\Phi$ is the Newtonian potential, $\rho$ the energy density and $v_i$ the velocity. 

Eq.~\eqref{eq:generalhij} is general as long as $\Phi\ll1$ and $v\ll1$, without any assumption on the density contrast $\delta\equiv\delta\rho/\bar\rho$. These conditions continue to hold in the non-linear regime: gravity remains weak and motions non-relativistic since $v^2\sim|\Phi|\ll1$ from the virial theorem. Only the evolution of the matter, encoded in $\Phi$ and $v_i$, differs. 

The continuation of the scalar source into the collapse regime is best understood in a coarse-grained picture~\cite{Baumann:2010tm,Carrasco:2012cv}. In Fourier space, two scalar modes $\mathbf q_{1,2}$ source a GW of momentum $\mathbf k\!=\!\mathbf q_1\!+\mathbf q_2$. For an effective description, we split the source momenta in Eq.~\eqref{eq:generalhij} at a scale $\Lambda$: modes with $q<\Lambda$ keep the perturbative quadratic source, while those with $q>\Lambda$ are integrated out into an effective anisotropic stress. Eq.~\eqref{eq:generalhij} then becomes
\begin{equation}
\label{eq:split_main}
h_{\mathbf{k}}''+2\Hcal h_{\mathbf{k}}'+k^2h_{\mathbf{k}}\!=\!16\pi G\!\left(\Pi^{\rm TT}_{\rm L}(\scalebox{0.85}{$q\!<\!\Lambda$})+\Pi^{\rm TT}_{\rm NL}(\scalebox{0.85}{$q\!>\!\Lambda$})\right)\!.
\end{equation}
For $k\ll q\sim a/R_{\rm }$, the GW wavelength exceeds the object size $R$. The short-scale stress $\Pi^{\rm TT}_{\rm NL}$ is then local on the GW wavelength and reduces to the quadrupole radiation of the collapsing objects. The phases between different local sources are uncorrelated, so they add incoherently and linearly in their number density. The cross term between the long- and short-wavelength modes vanishes for Gaussian fluctuations.

The two regimes must match at the nonlinear scale since they stem from the same source. In the linear regime, Euler and Poisson equations roughly yield 
$\Pi^{\rm TT}_{\rm L}(k)\sim a^2\bar\rho v_k^2\sim a^2\bar \rho\,(\mathcal H/k)^2\delta_k^2$.
Collapse happens once linear density fluctuations with wavenumber $k_{\rm NL}$ reach a threshold, say $\delta_\star\sim O(1)$. Let us denote the conformal Hubble rate at collapse with ${\cal H}_{\rm c}$. The resulting object is thus of size $R\sim a_{\rm c}/\knl$ with mass $M\sim \bar\rho R^3$ and typical velocities $v^2\sim GM/R \sim ({\cal H}_{\rm c}/\knl)^2$. The anisotropic stress in the nonlinear regime is then roughly given by 
$\Pi^{\rm TT}_{\rm NL}\sim a^2\bar\rho\left({{\cal H}_{\rm c}}/{\knl}\right)^2\sim \Pi^{\rm TT}_{\rm L}(\knl)$,
where the last step shows that $\Lambda\sim k_{\rm NL}$. Thus, the nonlinear stress is not an independent source, but a continuation of the SIGWs once the short modes collapse.

\textit{\textbf{Nonlinear and collapse scales.}} After entering the Hubble radius, density fluctuations grow in a constant gravitational potential. Their growth is dictated by the Poisson equation, namely
\begin{align}
\label{eq:delta_poisson}
\delta_{\mathbf{k}}(\eta) = \frac{2}{3}\left(\frac{k}{\cH}\right)^2\Phi_{\mathbf{k}}=\frac{2}{5}\left(\frac{k}{\cH}\right)^2\cR_{\mathbf{k}},
\end{align}
where in the last step we introduced the comoving curvature perturbation ${\cal R}$~\cite{Malik:2008im}. In an eMD era, $a\propto \eta^2$ and ${\cal H}=2/\eta$. As $\Phi_{\mathbf{k}}={\rm constant}$, $\delta_{\mathbf{k}}\propto(k/\cH)^2\propto a$. 

To define a nonlinear scale, we use the time when the root mean square of density fluctuations on scales $1/k$, that is $\hat\sigma(k,\eta)\equiv {\cal P}^{1/2}_\delta(k,\eta)$, reaches the threshold $\delta_\star$. In terms of the dimensionless curvature spectrum, this occurs when 
$\hat\sigma_{\rm c}(k_{\rm NL},\eta_{\rm c})= {(k_{\rm NL}\eta_{\rm c})^2}\mathcal{P}^{1/2}_{\mathcal{R}}(k_{\rm NL},0)/10=\delta_\star$.
We fix $\delta_\star=1$ from now on, although there is some uncertainty in its exact value. Denoting $\AR$ as the amplitude of $\mathcal{P}_{\mathcal{R}}(k_{\rm NL},0)$, we find
\begin{align}
\label{eq:kNL_A}
k_{\rm NL}/\cH_{\rm c}= {\AR^{-1/4}}\sqrt{{5}/{2}}\,.
\end{align}
Eq.~\eqref{eq:kNL_A} defines the natural nonlinear scale for Fourier-space calculations, such as the SIGWs. Note that collapse occurs long after horizon crossing, so $k_{\rm NL}\eta_{\rm c}\gg 1$.

Halo formation is better described in real space by the density contrast smoothed over a region of size $R$, with variance
$\sigma^2(R,\eta)\equiv\int d\ln k\,|W(kR)|^2\,\hat\sigma^2(k,\eta)$.
From peak theory~\cite{Bardeen:1985tr}, a region with peak height $\nu$
collapses once $\nu\,\sigma(R,\eta_{\rm c})=\delta_{\rm c}$, with $\delta_{\rm c}\simeq1.69$ in an eMD era \cite{Gunn:1972sv,Press:1973iz,Baumann:2022mni}. One finds $\sigma=f_W\hat \sigma$ with $f_W=\{1,1/2\}$ for a monochromatic and scale-invariant spectrum respectively, the latter with a sharp-$k$ (Heaviside) window function. The appropriate scale for halos is then the collapse scale $k_{\rm c}\sim 1/R$. Note that $k_{\rm c}$ corresponds to replacing $\delta_\star\to\delta_{\rm c}/(\nu f_W)$ in the definition of $k_{\rm NL}$, such that higher (but rarer) peaks collapse earlier and on larger scales, namely $k_{\rm c}\equiv\sqrt{\delta_{\rm c}/(\nu f_W)}\,k_{\rm NL}<k_{\rm NL}$ for $\nu f_W\gtrsim 1.7$.

\textit{\textbf{SIGWs beyond the linear regime.}} Eq.~\eqref{eq:generalhij} is formally solved via the Green's function method. Schematically, this yields, after reheating \cite{Kohri:2018awv,Inomata:2019zqy},
\begin{align}
\Omega_{\rm SIGW}(\eta,k)\sim
\left(\frac{k}{{\cal H}}\right)^2
&\int {\rm d} u\,{\rm d} v\,
\mathcal K(u,v)\,
\overline{I^2}(u,v,\eta,\eta_{\rm R})\nonumber
\\
&\hspace{1.5em}\times
\mathcal P_\mathcal{R}(uk)\mathcal P_\mathcal{R}(vk)\,,
\label{eq:Omega_eMD_schematic}
\end{align}
where $\eta_{\rm R}$ is the conformal time at reheating, $u$ and $v$ are the internal scalar momenta in units of $k$, and $\mathcal K$ is a geometric factor \cite{Domenech:2020ssp,Domenech:2024wao}. $\overline{I^2}$ is the oscillation-averaged kernel describing the evolution of the induced tensor modes after integrating the scalar transfer functions \cite{Domenech:2021ztg}. 

In the linear regime, we can integrate Eq.~\eqref{eq:Omega_eMD_schematic} using the linear solution of $\Phi$. In the nonlinear regime, there is mode coupling already at the level of $\delta$, and Eq.~\eqref{eq:Omega_eMD_schematic} stops being useful, unless nonlinear transfer functions are known. For a scale-invariant spectrum, one conservatively cuts the source at the nonlinear scale at reheating \cite{Assadullahi:2009nf,Inomata:2019zqy}, that is $k_{\rm NL}(\eta_{\rm c}=\eta_{\rm R})$ \eqref{eq:kNL_A}. For a gradual transition, the GW signal is strongly suppressed at $k_{\rm NL}$ by cancellations in the kernel \cite{Inomata:2019zqy} and underestimates the amplitude found in simulations \cite{Fernandez:2023ddy}. For a monochromatic spectrum peaked at $k_\star$ \cite{Kohri:2018awv}, the cut is at $\eta_{\rm c}(k_{\rm NL}=k_\star)$.

A more physical picture is the following. Different $\delta_{\mathbf{k}}$ modes reach the nonlinear regime at different times. After collapse, the coarse-grained $\delta_{\mathbf k}$ freezes for $k\ll\Lambda$ as it decouples from the expansion. One can then invert the Eq.~\eqref{eq:delta_poisson} to find the evolution of $\Phi_\mathbf{k}$ in terms of a constant $\delta_{\mathbf{k}}$, namely $\Phi_\mathbf{k}\propto ({\cal H}/k)^2$. Because of the $(k\eta)^{-2}$ suppression, its contribution to SIGWs \eqref{eq:Omega_eMD_schematic} quickly becomes subdominant in the nonlinear regime. It only matters close to the nonlinear time, when the source is largest. This picture is valid because a tensor mode $k$ is induced mainly by scalar modes of similar wavenumber.

With this intuition, we continue Eq.~\eqref{eq:Omega_eMD_schematic} into the nonlinear regime via a nonlinear, continuous transfer function given by
\begin{equation}
\label{eq:Teff}
    T_{\rm eff}(k,\eta)\equiv 
    \begin{cases}
    T_{\rm L}(k,\eta)& \eta\leq\eta_{\rm c}(k)\\
    T_{\rm NL}(k,\eta)=\left(\eta_{\rm c}(k)/\eta\right)^2& \eta>\eta_{\rm c}(k)
    \end{cases}
    \,,
\end{equation}
where $T_{\rm L}(k,\eta)$ is the standard linear transfer function and $\eta_{\rm c}(k)$ is given by \eqref{eq:kNL_A}. The improved kernel in Eq.~\eqref{eq:Omega_eMD_schematic} at reheating is the standard second-order source \cite{Kohri:2018awv,Domenech:2021ztg} but for $\Phi_{\rm eff}(k,\eta)=T_{\rm eff}(k,\eta)\Phi(k,0)$ (see SM). Note that earlier attempts \cite{Kawasaki:2023rfx} used fitting formulae for the nonlinear transfer function calibrated on late-time simulations~\cite{Peacock:1996ci}, and thus missed the time dependence of $\Phi$. 

\textit{\textbf{GWs from collapsing structures.}} The genuinely nonlinear contribution comes from the collapse dynamics. After $\eta_{\rm c}$, the density field forms structures that source GWs directly through their anisotropic motion. For wavelengths longer than the object, but shorter than the Hubble radius, a single collapsing patch radiates as a quadrupole with emitted energy per logarithmic frequency $\omega$ given by \cite{Maggiore:2007ulw}
\begin{equation}
\label{eq:quad_main}
\frac{\td E_{\rm GW}}{\td\ln\omega}
=\frac{4\pi G}{5}\,\omega^7\sum_{ij}\big|\widetilde Q_{ij}(\omega)\big|^2 ,
\end{equation}
where $\widetilde Q_{ij}$ is the Fourier transform of the traceless mass quadrupole. Different patches collapse with uncorrelated phases, and their contributions add incoherently. The GW spectral shape is thus set by the evolution of $Q_{ij}$. 
 
Assuming all matter collapses into patches of mass $M$, their number density is $n=\rho/M$, and the signal at emission is the single-patch emission averaged over shapes, namely
\begin{equation}
\label{eq:Omega_patch}
\Ogw(\omega)\simeq\frac{1}{M}\,\left\langle\frac{\td E_{\rm GW}}{\td\ln\omega}\right\rangle_{\rm shape}\,,
\end{equation}
which is subsequently diluted by a factor $a_{\rm c}/a$ until reheating. Frequencies below the inverse collapse time see only the decoupling and slow deformation of the patch. Higher frequencies resolve the final collapse and subsequent dynamical deformations caused by infall and mergers. We discuss the two regimes separately below.

\textit{\textbf{Zel'dovich pancakes.}} The initial evolution of an overdense patch after it decouples from the Hubble flow is well described by the Zel'dovich approximation~\cite{Zeldovich:1969sb}. The patch is an ellipsoid with three principal axes. It first collapses along the shortest axis into a pancake, while the other two lag behind. This anisotropic deformation causes a time-dependent quadrupole and sources GWs. At low frequencies, the spectrum rises linearly with frequency, namely~\cite{Dalianis:2020gup}
\begin{equation}
\label{eq:single}
    \frac{\td E_{\rm GW}}{\td\ln \omega}\propto \hat\sigma^2\, \omega\, \mathcal{D}_{\rm panc},
\end{equation}
where $\mathcal{D}_{\rm panc}$ describes deformation with respect to the spherically symmetric configuration. 

Summing over collapsing objects, and considering the subsequent dilution, yields a signal at reheating given by
\begin{equation}
\label{eq:OmegaLF}
\Ogw^{\rm panc}(k)\simeq\frac{\AR}{375\pi}\,\left(\frac{\Hrh}{\kc}\right)^{3}\frac{k}{\Hrh}\ \mathcal{I}_{\rm panc}.
\end{equation}
The factor $(\Hrh/\kc)^3$ corresponds to the inverse number of collapsing patches per Hubble volume at reheating, while ${\mathcal I}_{\rm panc}\sim \mathcal O(1)$ is the shape average of $\mathcal{D}_{\rm panc}$. The linear $k$ slope in Eq.~\eqref{eq:OmegaLF} is universal and is valid in the low-frequency regime, that is $\omega t_{\rm c}\lesssim 1$. The linear tail therefore spans from the Hubble scale up to the inverse collapse time $t_{\rm c}$, namely
\begin{equation}
\label{eq:kIR}
   {\cal H}_{\rm c}<k< k_{\rm  Z}\simeq\,a_{\rm c}/t_{\rm c}\simeq3\Hcal_{\rm c}/2\,,
\end{equation}
where we used $t_{\rm c}=2/(3H_{\rm c})$.

\textit{\textbf{Halo dynamics.}} At frequencies above the inverse collapse time, $\omega t_{\rm c}\gtrsim 1$ ($k\gtrsim k_{\rm Z}$), GWs resolve the first free-fall plunge, when a halo forms by (partial) virialization, and the following infall and mergers onto the new halo. This is the regime where numerical simulations are required for a precise estimate \cite{Eggemeier:2022gyo,Fernandez:2023ddy,Escriva:2026blk}. Our aim is to complement simulations with an analytical understanding by identifying the key dynamical scales and relating the GW spectral slope to the process that produces it.

We first focus on the relevant scales. A reasonable expectation is that the plunge stops emitting GWs around virialization, where the typical dynamical scale is the virial crossing time $t_{\rm vir}$. This is the time that substructure moving at $\langle v_{\rm vir}^2\rangle\simeq GM/R_{\rm vir}$ takes to cross a halo with $M=4\pi/3\delta_{\rm vir} \bar\rho R_{\rm vir}^3$. Its inverse is given by
$
t_{\rm vir}^{-1}\sim\left({GM}/{R_{\rm vir}^3}\right)^{1/2}=\left({\delta_{\rm vir}}/{2}\right)^{1/2}H_{\rm c}\,,$
where $\delta_{\rm vir}=18\pi^2$ for spherical collapse \cite{Gunn:1972sv,Baumann:2022mni}, and the corresponding GW wavenumber is
\begin{align}
\label{eq:kvir}
k_{\rm vir}\simeq{2a_{\rm c}}/{t_{\rm vir}}=\left(2\,\delta_{\rm vir}\right)^{1/2}\cH_{\rm c}=6\pi\,\cH_{\rm c}\,,
\end{align}
where here we add a factor $2$ because the quadrupole oscillates at twice the typical dynamical frequency. GWs from the first plunge therefore span $k_{\rm Z}<k<k_{\rm vir}$.

Processes after virialization depend on the primordial spectrum and the resulting halo density profile. For a monochromatic spectrum, the outer profile follows $\rho_{\rm halo}\propto r^{-3}$ \cite{Delos:2017thv,Delos:2018ueo}. We also expect little infall or mergers, since there is only a single scale. In contrast, for a scale-invariant spectrum, halos grow via infall and mergers. In this case, matter falls onto a halo with $\rho_{\rm halo}\propto r^{-\lambda}$ \cite{Navarro:1996gj,Vogelsberger:2010eh,Delos:2018ueo}. For example, in the outer regions of young halos with an NFW profile \cite{Navarro:1996gj} we find $2<\lambda<2.6$. We take $\lambda\sim 9/4$ as a representative value, which corresponds to self-similar collapse \cite{Fillmore:1984wk,Bertschinger:1985pd,Vogelsberger:2010eh} and yields a spectral slope in agreement with simulations (see below).  

The outer profile $\rho_{\rm halo}\propto r^{-9/4}$ extends inward to the first pericenter of infalling orbits, which simulations find at $R_{\rm PC}\approx (0.1$--$0.2)\, R_{\rm vir}$ \cite{Vogelsberger:2010eh,Wetzel:2010kz}, defining another key scale. The GW wavenumber at pericenter crossing is given by $k_{\rm PC}\approx (R_{\rm PC}/R_{\rm vir})^{-9/8}k_{\rm vir}$. For the range considered, we find $k_{\rm PC}\approx (6$--$13) k_{\rm vir}$. We take the upper value as an optimistic cut-off. For $k>k_{\rm PC}$, the dynamics are more complicated and depend on the inner core profile and, thus, we consider that GWs from infall and mergers span $k_{\rm vir}<k<k_{\rm PC}$.

We now estimate the spectral slope of the resulting GWs as follows. We effectively model both processes by a deformed shell falling towards the center, either the patch itself or a halo with density $\rho_{\rm halo}(r)$. Inside turnaround, each axis approximately follows energy conservation,
\begin{equation}
\label{eq:energyconservation}
   \dot r^2/2\approx {GM_{<r}}/{r}\,,
\end{equation}
where $M_{<r}$ is the enclosed mass. Integrating \eqref{eq:energyconservation} gives
\begin{align}
\label{eq:rt}
r(t)\propto(t_{\rm d}-t)^{p_{\rm d}}\,,
\end{align}
where $p_{\rm d}=2/3$ for $M_{<r}={\rm constant}$ and $p_{\rm d}=2/\lambda$ for $M_{<r}\propto r^{3-\lambda}$ with $2<\lambda<3$. Note that for $\lambda<2$, the gravitational potential is finite at $r=0$ and Eq.~\eqref{eq:rt} does not hold, providing another reason for a cut-off at $k_{\rm PC}$.

We compute the emitted spectrum by inserting Eq.~\eqref{eq:rt} into Eq.~\eqref{eq:quad_main}, which gives
\begin{equation}
\label{eq:halo_slope}
\Ogw\propto k^{\,5-4p_{\rm d}}.
\end{equation}
The spectral slope is thus related to the dynamical process and inner structure of the halo. The first plunge corresponds to free-fall with $t_{\rm d}\approx t_{\rm c}$ and $p_{\rm d}=2/3$, leading to $\Ogw\propto k^{7/3}$ for $k_{\rm Z}<k<k_{\rm vir}$. For infall onto a newly formed halo, $t_{\rm d}> t_{\rm c}$ is the arrival time of the shell, and we have $p_{\rm d}\approx 8/9$, giving $\Ogw\propto k^{13/9}$ for $k_{\rm vir}<k<k_{\rm PC}$. A naive matching of amplitudes at the relevant scales agrees with simulations (see below).

\begin{figure}
    \centering
\includegraphics[width=0.99\linewidth]{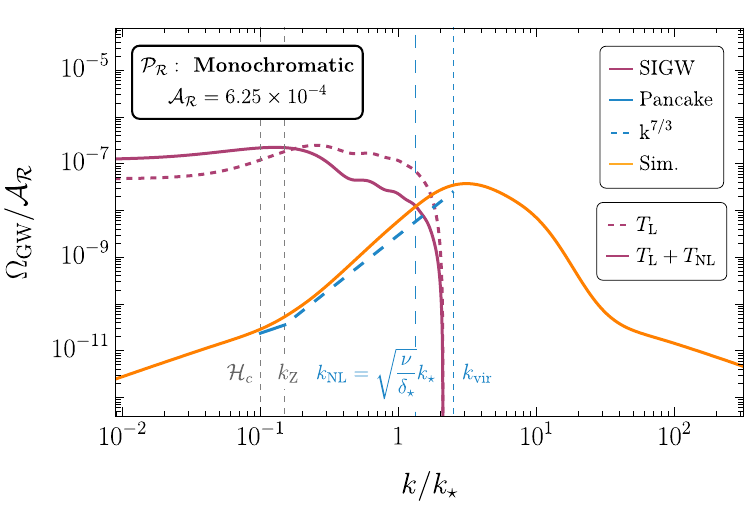}
    \caption{\it The GW signal for a monochromatic spectrum. The SIGW spectrum is shown in magenta: dashed includes only the linear evolution, while solid also accounts for the nonlinear one.  Our collapse contribution extends the SIGW spectrum to $k>k_\star$ (blue) and agrees with simulations (orange) with $\hat\sigma=0.01$ \cite{Escriva:2026blk}. All three contributions scale as ${\cal A}_{\cal R}$ when expressed in terms of $k/k_\star$. See how they meet at $k_{\rm NL}$.} 
    \label{fig:Mono_main}
\end{figure}

\textit{\textbf{GWs from a monochromatic spectrum.}} We now gather our estimates and compare them with simulations. We start with the monochromatic spectrum ${\cal P}^{\rm mono}_{\mathcal R}(k)
    =
    \AR\,
    \delta\!\left(\ln({k}/{k_\star})\right)$. 
Here, the collapse scale is $k_c=k_\star$. For the nonlinear scale, we use $\nu=3$ with $k_{\rm NL} =k_\star\,\sqrt{\nu/\delta_{\rm c}} $, since these are the peaks that dominate the GW signal in simulations \cite{Escriva:2026blk}. We show our results and the GWs from simulations \cite{Escriva:2026blk} in Fig.~\ref{fig:Mono_main}.  We report analytical approximations in Eqs.~\eqref{eq:SIGWsmono} and \eqref{eq:collmono}.

We find that $k_{\rm Z}$ \eqref{eq:kIR} and $k_{\rm vir}$ \eqref{eq:kvir} match the change of slope and peak in the GW spectrum from simulations \cite{Escriva:2026blk}. The slope towards the peak is close to the free-fall estimate $\Omega_{\rm GW}\propto k^{7/3}$, confirming our expectations. 
The amplitude scaling follows from Eq.~\eqref{eq:quad_main}. With $\widetilde Q\sim MR^2\,t_{\rm dyn}$, the halos radiate at the dynamical frequency $\omega\sim1/t_{\rm dyn}\sim v/R$. Using $GM/R=v^2$, the emitted energy $\omega^7|\widetilde Q|^2$ reduces to $E_{\rm GW}\sim Mv^7$, independent of the collapse stage. At $\eta_{\rm c}$ the velocity is $v\sim{\cal A}_{\cal R}^{1/4}$ and the peak scales as ${\cal A}_{\cal R}^{5/4}$, when including the redshift factor $({\cal H}_{\rm R}/{\cal H}_{\rm c})^2$. Our scaling estimate agrees and generalizes that of Ref.~\cite{Fernandez:2023ddy}. Remarkably, matching anchored to the Zel'dovich estimate yields amplitudes similar to those of simulations. This is consistent with the expectation that the GW spectrum from collapse is continuous.

The SIGW signal is mostly flat and scales as ${\cal A}_{\cal R}$, which comes from effectively cutting the GW source at $\eta_{\rm c}(k_\star)$, namely $\Omega^{\rm mono}_{\rm SIGW}\propto {\cal A}_{\cal R}^2(\eta_{\rm c}/\eta_{\rm R})^4\propto {\cal A}_{\cal R}^2({\cal H}_{\rm R}/{\cal H}_{\rm c})^4\propto {\cal A}_{\cal R}$. The effect from the nonlinear transfer function constructively (destructively) adds to the linear estimate at low (high) frequencies. The SIGW spectrum meets the GWs from collapse at $k\simeq k_{\rm NL}$. Note that the collapse signal \eqref{eq:OmegaLF} also scales as ${\cal A}_{\cal R}$ when normalized to $k/k_{\star}$. From our results, we conclude that SIGWs have the larger amplitude for ${\cal A}_{\cal R}<0.07$ and that the collapse signal lies entirely under the SIGWs for ${\cal A}_{\cal R}<10^{-6}$.

\begin{figure}
\centering
\includegraphics[width=0.49\textwidth]{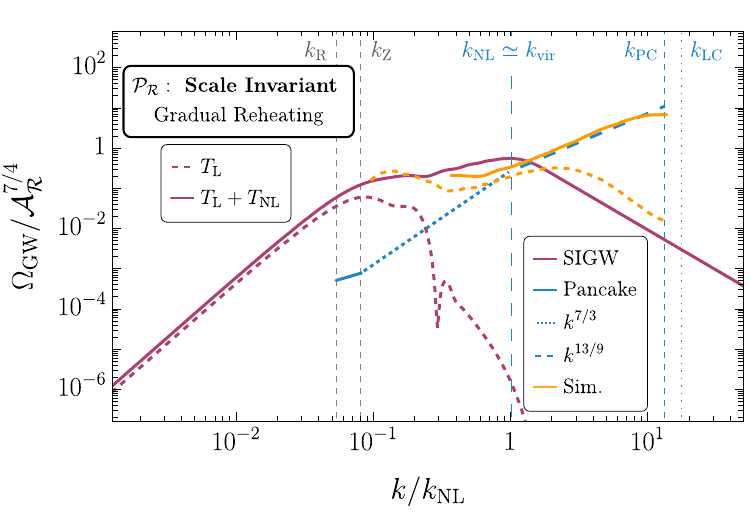}
\caption{\it The bridge for a scale-invariant spectrum and gradual reheating. The SIGW estimate (magenta) is improved from Ref.~\cite{Inomata:2019zqy} (dashed) by the nonlinear transfer function (solid). The infall contributions take over above $k_{\rm NL}$, while the pancake and plunge (blue) are subdominant. For simulations~\cite{Fernandez:2023ddy} (orange), we show (lower) higher lattice resolutions as (dashed) solid  lines, which fixed ${\cal A}_{\cal R}=5.4\times10^{-5}$. All contributions exhibit the same $\AR^{7/4}$ scaling.}
\label{fig:bridge}
\end{figure}

\textit{\textbf{GWs from a scale-invariant spectrum.}} We move on to the scale-invariant spectrum ${\cal P}^{\rm s.i.}_{\cal R}={\cal A}_{\cal R}$. We show our results and those of simulations \cite{Fernandez:2023ddy} in Fig.~\ref{fig:bridge}. For the improved SIGWs, we use Eq.~\eqref{eq:Teff} with $\eta_{\rm c}(q)=\eta_{\rm R}\,k_{\rm NL}(\eta_{\rm R})/q$, where $q\equiv \max(u,v)\times k$, the time when the largest wavenumber enters the nonlinear regime. Analytical approximations are given in Eqs.~\eqref{eq:SIGWsi} and \eqref{eq:collsi}. Since nonlinear modes decouple and evolve independently of the background before reheating, they are not subject to the subhorizon decay that linear modes experience during reheating. The nonlinear transfer functions end up effectively removing the cancellations at $k_{\rm NL}$ found in Ref.~\cite{Inomata:2019zqy}.

We find that our improved SIGW estimate agrees well with the results of simulations at $k=k_{\rm NL}$ and, similarly, for our naive matching of the GWs from collapse.  In particular, we find that $\Omega_{\rm GW,coll}\propto k^{13/9}\approx k^{1.44}$ for $k>k_{\rm vir}$, while a fit from simulations suggested $\Omega_{\rm GW,coll}\propto k^{3/2}$ \cite{Fernandez:2023ddy}. We thus believe that infall onto a newly formed halo explains the slope of simulations \cite{Fernandez:2023ddy}. We also see that $k_{\rm vir}$ \eqref{eq:kvir} gives a good estimate for the onset of the GWs from infall and mergers. Moreover, the SIGWs and GWs from collapse universally scale as ${\cal A}_{\cal R}^{7/4}$. The latter shows no redshift, since the signal is dominated by the heaviest structures formed during reheating.

As only a single scale dominates, we find it more sensible to define the collapse scale as in the monochromatic case, that is $k_c=\sqrt{1.69/3}\,k_{\rm NL}$, further supported by the good agreement found in both cases. The SIGWs are sensitive to the nonlinear cutoff, which yields  $\Omega^{\rm s.i.}_{\rm SIGWs}\propto {\cal A}_{\cal R}^2 (k_{\rm NL}/\cH_{\rm R})\sim {\cal A}_{\cal R}^{7/4}$. The slightly higher amplitude of SIGWs at $k_{\rm NL}$ likely comes from a small modification of $T_{\rm NL}$ from the decay of $\Phi$.

We now derive implications from our analytical understanding. First, the GW spectrum in the infall regime should not be an exact power law because the density profile is not. We expect a smooth turnover. Second, we find that the light-crossing time \cite{Fernandez:2023ddy}, $t_{\rm LC}\sim 2 R_{\rm vir}$, does not describe the location of the GW peak. This cut-off, introduced to conservatively prevent numerical artifacts, is not a dynamical scale and can exclude smaller structures from radiating GWs as they infall.

For instance, we find that the corresponding GW wavenumber, $k_{\rm LC}=2\pi a_{\rm c}/t_{\rm LC}$, does not describe the peak position nor its amplitude in the monochromatic case. In fact, $k_{\rm LC}$ can be arbitrarily large since $k_{\rm LC}/k_{\rm vir}\propto {\cal A}_{\cal R}^{-1/4}$. Furthermore, in the scale-invariant case, it would imply $\Omega_{\rm GW}^{\rm peak}\propto {\cal A}_{\cal R}^{7/4} (k_{\rm LC}/k_{\rm vir})^{3/2}\propto {\cal A}_{\cal R}^{11/8}$, which is against the expectation that $\Omega_{\rm GW}^{\rm peak}\propto v^7$. It is more plausible that the GW spectrum peaks at a dynamical scale with $k_{\rm peak}\propto k_{\rm vir}$, as happens for our cut at $k_{\rm PC}$. Interestingly, we find that $k_{\rm PC}$ falls around the numerical resolution of Ref.~\cite{Fernandez:2023ddy} where there is a turnover hint. Higher-resolution numerical simulations will be able to check whether our expectation is correct.

\textit{\textbf{Discussion and conclusion.}} Our results provide the first analytical description of the GW spectrum generated during an eMD era across the linear and nonlinear regimes, from the low-frequency tail to the peak, and explain and extend existing simulations. This offers a reference spectrum for future simulations and searches. Our SIGW templates could be further calibrated with simulations via the uncertainty in $\delta_\star$.

Crucially, our results imply a conservative bound on the measurable amplitude of primordial fluctuations, since a gradual transition yields the minimum production of GWs \cite{Inomata:2019zqy,Inomata:2019ivs} (see also Refs.~\cite{Inomata:2020lmk,Lozanov:2026dgu,Gouttenoire:2026pmp,Gouttenoire:2026pem,He:2026neq}). From our estimates and assuming $\eta_c(k_\star)<\eta_{\rm R}$, we find that the maximum GW amplitude is roughly $\Omega^{\rm max}_{\rm GW,0}h^2\sim10^{-5}\,(\cH_{\rm R}/k_\star)^{2}\times\AR$  and $\Omega^{\rm max}_{\rm GW,0}h^2\sim10^{-3}\,\AR^{7/4}$ for the monochromatic and scale-invariant spectrum.  For the latter we used $k_{\rm PC}=13k_{\rm vir}$ as the optimistic cut-off, although GW production probably continues beyond it. 

Since projected power-law integrated sensitivity curves of SKA, LISA and ET reach $\Omega_{\rm GW,0}h^2\sim 10^{-14}$--$10^{-13}$ \cite{Thrane:2013oya,Schmitz:2020syl,Crowder:2005nr,Punturo:2010zz,LIGOScientific:2014pky,Janssen:2014dka,Reitze:2019iox,AEDGE:2019nxb,Badurina:2019hst,Sesana:2019vho,Garcia-Bellido:2021zgu,KAGRA:2021kbb,Blas:2021mqw,LISACosmologyWorkingGroup:2022jok,NANOGrav:2023hvm}, we find that in the next decades we may be able to probe $\AR>(1$--$5)\times 10^{-6}$ and $\AR>(0.5$--$2)\times 10^{-6}$ for a monochromatic and scale-invariant spectrum, respectively. These are remarkable prospects as they lie not too far from the CMB amplitude ${\cal A}_{\cal R}\sim2\times 10^{-9}$ \cite{Planck:2018vyg} and probe inflationary models with mild enhancements on small scales \cite{Ozsoy:2023ryl}. At these amplitudes, we do not expect significant PBH formation \cite{Harada:2016mhb,Saito:2024hlj}, but it is a complementary signature at larger values.

Lastly, a sudden transition would induce a nonlinear version of the poltergeist mechanism \cite{Inomata:2025wiv}, thereby greatly enhancing GW production. In fact, based on our discussions, we expect a sudden transition to cause blast waves as the overdensities are instantaneously converted into radiation (see Refs.~\cite{Kozaczuk:2021wcl,Vanvlasselaer:2026vkh,Klipfel:2026nzx} for related ideas in the PBH reheating scenario). This is probably within reach of relativistic hydrodynamic simulations with initial conditions from N-body simulations. Future applications of our work include the exploration of the GWs from the Poisson number density fluctuations of PBHs and oscillons \cite{Papanikolaou:2020qtd,Domenech:2020ssp,Lozanov:2026dgu,Gouttenoire:2026pmp,Gouttenoire:2026pem} and analytical predictions of the high-frequency tail of the GWs from structure formation.

\textit{\textbf{Acknowledgments.}}
We thank Lorenzo De Ros, Christopher Gerlach, Yann Gouttenoire, Antonio Iovino, Kazunori Kohri, Misao Sasaki and Chul-Moon Yoo for useful discussions. NL acknowledges support by the Cluster of Excellence ``PRISMA$^{++}$'' funded by the German Research Foundation (DFG) within the German Excellence Strategy (Project No. 390831469) and the 
German Academic Scholarship Foundation for the award of a PhD fellowship. This research is supported by the DFG under the Emmy-Noether program, project number 496592360, and by the JSPS KAKENHI grant No. JP24K00624.

\bibliographystyle{apsrev4-2}
\bibliography{Letter}

@article{Eggemeier:2021smj,
    author = "Eggemeier, Benedikt and Schwabe, Bodo and Niemeyer, Jens C. and Easther, Richard",
    title = "{Gravitational collapse in the postinflationary Universe}",
    eprint = "2110.15109",
    archivePrefix = "arXiv",
    primaryClass = "astro-ph.CO",
    doi = "10.1103/PhysRevD.105.023516",
    journal = "Phys. Rev. D",
    volume = "105",
    number = "2",
    pages = "023516",
    year = "2022"
}

@article{Vanvlasselaer:2026vkh,
    author = "Vanvlasselaer, Miguel and Trifinopoulos, Sokratis and Klipfel, Alexandra P. and Kaiser, David I.",
    title = "{Shocks from Exploding Primordial Black Holes in the Early Universe}",
    eprint = "2603.15746",
    archivePrefix = "arXiv",
    primaryClass = "astro-ph.CO",
    reportNumber = "CERN-TH-2026-048, MIT-CTP/5978",
    month = "3",
    year = "2026",
    journal=""
}

@article{Klipfel:2026nzx,
    author = "Klipfel, Alexandra P. and Vanvlasselaer, Miguel and Trifinopoulos, Sokratis and Kaiser, David I.",
    title = "{Baryogenesis from Exploding Primordial Black Holes}",
    eprint = "2603.29024",
    archivePrefix = "arXiv",
    primaryClass = "hep-ph",
    reportNumber = "MIT-CTP/6015 , CERN-TH-2026-078",
    month = "3",
    year = "2026",
    journal = ""
}

@article{Zhao:2008wd,
    author = "Zhao, D. H. and Jing, Y. P. and Mo, H. J. and Boerner, G.",
    title = "{Accurate universal models for the mass accretion histories and concentrations of dark matter halos}",
    eprint = "0811.0828",
    archivePrefix = "arXiv",
    primaryClass = "astro-ph",
    doi = "10.1088/0004-637X/707/1/354",
    journal = "Astrophys. J.",
    volume = "707",
    pages = "354--369",
    year = "2009"
}

@article{Kozaczuk:2021wcl,
    author = "Kozaczuk, Jonathan and Lin, Tongyan and Villarama, Ethan",
    title = "{Signals of primordial black holes at gravitational wave interferometers}",
    eprint = "2108.12475",
    archivePrefix = "arXiv",
    primaryClass = "astro-ph.CO",
    doi = "10.1103/PhysRevD.105.123023",
    journal = "Phys. Rev. D",
    volume = "105",
    number = "12",
    pages = "123023",
    year = "2022"
}

@article{Eggemeier:2020zeg,
    author = "Eggemeier, Benedikt and Niemeyer, Jens C. and Easther, Richard",
    title = "{Formation of inflaton halos after inflation}",
    eprint = "2011.13333",
    archivePrefix = "arXiv",
    primaryClass = "astro-ph.CO",
    doi = "10.1103/PhysRevD.103.063525",
    journal = "Phys. Rev. D",
    volume = "103",
    number = "6",
    pages = "063525",
    year = "2021"
}

@article{Eggemeier:2023nyu,
    author = "Eggemeier, Benedikt and Hayman, Peter and Niemeyer, Jens C. and Easther, Richard",
    title = "{Postinflationary structure formation boosted by parametric self-resonance}",
    eprint = "2311.08780",
    archivePrefix = "arXiv",
    primaryClass = "astro-ph.CO",
    doi = "10.1103/PhysRevD.109.043521",
    journal = "Phys. Rev. D",
    volume = "109",
    number = "4",
    pages = "043521",
    year = "2024"
}

@article{Navarro:1996gj,
    author = "Navarro, Julio F. and Frenk, Carlos S. and White, Simon D. M.",
    title = "{A Universal density profile from hierarchical clustering}",
    eprint = "astro-ph/9611107",
    archivePrefix = "arXiv",
    doi = "10.1086/304888",
    journal = "Astrophys. J.",
    volume = "490",
    pages = "493--508",
    year = "1997"
}

@article{Vogelsberger:2010eh,
    author = "Vogelsberger, Mark and Mohayaee, Roya and White, Simon D. M.",
    title = "{Nonspherical similarity solutions for dark halo formation}",
    eprint = "1007.4195",
    archivePrefix = "arXiv",
    primaryClass = "astro-ph.CO",
    doi = "10.1111/j.1365-2966.2011.18605.x",
    journal = "Mon. Not. Roy. Astron. Soc.",
    volume = "414",
    pages = "3044",
    year = "2011"
}

@article{Wetzel:2010kz,
    author = "Wetzel, Andrew R.",
    title = "{On the Orbits of Infalling Satellite Halos}",
    eprint = "1001.4792",
    archivePrefix = "arXiv",
    primaryClass = "astro-ph.CO",
    doi = "10.1111/j.1365-2966.2010.17877.x",
    journal = "Mon. Not. Roy. Astron. Soc.",
    volume = "412",
    pages = "49",
    year = "2011"
}

@article{Ganjoo:2023fgg,
    author = "Ganjoo, Himanish and Delos, M. Sten",
    title = "{Simulations of gravitational heating due to early matter domination}",
    eprint = "2306.14961",
    archivePrefix = "arXiv",
    primaryClass = "astro-ph.CO",
    doi = "10.1088/1475-7516/2024/04/015",
    journal = "JCAP",
    volume = "04",
    pages = "015",
    year = "2024"
}

@article{Delos:2017thv,
    author = "Delos, M. Sten and Erickcek, Adrienne L. and Bailey, Avery P. and Alvarez, Marcelo A.",
    title = "{Are ultracompact minihalos really ultracompact?}",
    eprint = "1712.05421",
    archivePrefix = "arXiv",
    primaryClass = "astro-ph.CO",
    doi = "10.1103/PhysRevD.97.041303",
    journal = "Phys. Rev. D",
    volume = "97",
    number = "4",
    pages = "041303",
    year = "2018"
}

@article{Delos:2018ueo,
    author = "Delos, M. Sten and Erickcek, Adrienne L. and Bailey, Avery P. and Alvarez, Marcelo A.",
    title = "{Density profiles of ultracompact minihalos: Implications for constraining the primordial power spectrum}",
    eprint = "1806.07389",
    archivePrefix = "arXiv",
    primaryClass = "astro-ph.CO",
    doi = "10.1103/PhysRevD.98.063527",
    journal = "Phys. Rev. D",
    volume = "98",
    number = "6",
    pages = "063527",
    year = "2018"
}

@article{Assadullahi:2009nf,
    author = "Assadullahi, Hooshyar and Wands, David",
    title = "{Gravitational waves from an early matter era}",
    eprint = "0901.0989",
    archivePrefix = "arXiv",
    primaryClass = "astro-ph.CO",
    doi = "10.1103/PhysRevD.79.083511",
    journal = "Phys. Rev. D",
    volume = "79",
    pages = "083511",
    year = "2009"
}

@article{Alabidi:2013lya,
    author = "Alabidi, Laila and Kohri, Kazunori and Sasaki, Misao and Sendouda, Yuuiti",
    title = "{Observable induced gravitational waves from an early matter phase}",
    eprint = "1303.4519",
    archivePrefix = "arXiv",
    primaryClass = "astro-ph.CO",
    doi = "10.1088/1475-7516/2013/05/033",
    journal = "JCAP",
    volume = "05",
    pages = "033",
    year = "2013"
}

@article{Erickcek:2011us,
    author = "Erickcek, Adrienne L. and Sigurdson, Kris",
    title = "{Reheating Effects in the Matter Power Spectrum and Implications for Substructure}",
    eprint = "1106.0536",
    archivePrefix = "arXiv",
    primaryClass = "astro-ph.CO",
    doi = "10.1103/PhysRevD.84.083503",
    journal = "Phys. Rev. D",
    volume = "84",
    pages = "083503",
    year = "2011"
}

@article{Lee:2020wfn,
    author = "Lee, Vincent S. H. and Mitridate, Andrea and Trickle, Tanner and Zurek, Kathryn M.",
    title = "{Probing Small-Scale Power Spectra with Pulsar Timing Arrays}",
    eprint = "2012.09857",
    archivePrefix = "arXiv",
    primaryClass = "astro-ph.CO",
    doi = "10.1007/JHEP06(2021)028",
    journal = "JHEP",
    volume = "06",
    pages = "028",
    year = "2021"
}

@article{Barenboim:2021swl,
    author = "Barenboim, Gabriela and Blinov, Nikita and Stebbins, Albert",
    title = "{Smallest remnants of early matter domination}",
    eprint = "2107.10293",
    archivePrefix = "arXiv",
    primaryClass = "astro-ph.CO",
    reportNumber = "IFIC 21/29, FERMILAB-PUB-21-321-AE-T",
    doi = "10.1088/1475-7516/2021/12/026",
    journal = "JCAP",
    volume = "12",
    number = "12",
    pages = "026",
    year = "2021"
}

@article{Delos:2021rqs,
    author = "Delos, M. Sten and Linden, Tim",
    title = "{Dark matter microhalos in the solar neighborhood: Pulsar timing signatures of early matter domination}",
    eprint = "2109.03240",
    archivePrefix = "arXiv",
    primaryClass = "astro-ph.CO",
    doi = "10.1103/PhysRevD.105.123514",
    journal = "Phys. Rev. D",
    volume = "105",
    number = "12",
    pages = "123514",
    year = "2022"
}

@article{Harada:2016mhb,
    author = "Harada, Tomohiro and Yoo, Chul-Moon and Kohri, Kazunori and Nakao, Ken-ichi and Jhingan, Sanjay",
    title = "{Primordial black hole formation in the matter-dominated phase of the Universe}",
    eprint = "1609.01588",
    archivePrefix = "arXiv",
    primaryClass = "astro-ph.CO",
    reportNumber = "RUP-16-25, OCU-PHYS-454, AP-GR-134, KEK-TH-1929, KEK-COSMO-197",
    doi = "10.3847/1538-4357/833/1/61",
    journal = "Astrophys. J.",
    volume = "833",
    number = "1",
    pages = "61",
    year = "2016"
}

@article{Ballesteros:2019hus,
    author = "Ballesteros, Guillermo and Rey, Juli{\'a}n and Rompineve, Fabrizio",
    title = "{Detuning primordial black hole dark matter with early matter domination and axion monodromy}",
    eprint = "1912.01638",
    archivePrefix = "arXiv",
    primaryClass = "astro-ph.CO",
    doi = "10.1088/1475-7516/2020/06/014",
    journal = "JCAP",
    volume = "06",
    pages = "014",
    year = "2020"
}

@article{DeLuca:2021pls,
    author = "De Luca, Valerio and Franciolini, Gabriele and Kehagias, Alex and Pani, Paolo and Riotto, Antonio",
    title = "{Primordial black holes in matter-dominated eras: The role of accretion}",
    eprint = "2112.02534",
    archivePrefix = "arXiv",
    primaryClass = "astro-ph.CO",
    doi = "10.1016/j.physletb.2022.137265",
    journal = "Phys. Lett. B",
    volume = "832",
    pages = "137265",
    year = "2022"
}

@article{Saito:2024hlj,
    author = "Saito, Daiki and Harada, Tomohiro and Koga, Yasutaka and Yoo, Chul-Moon",
    title = "{Revisiting spins of primordial black holes in a matter-dominated era based on peak theory}",
    eprint = "2409.00435",
    archivePrefix = "arXiv",
    primaryClass = "gr-qc",
    reportNumber = "RUP-24-13, YITP-24-103",
    doi = "10.1088/1475-7516/2024/11/064",
    journal = "JCAP",
    volume = "11",
    pages = "064",
    year = "2024"
}

@article{Kawasaki:1999na,
    author = "Kawasaki, M. and Kohri, Kazunori and Sugiyama, Naoshi",
    title = "{Cosmological constraints on late time entropy production}",
    eprint = "astro-ph/9811437",
    archivePrefix = "arXiv",
    reportNumber = "RESCEU-7-99, KUNS-1546",
    doi = "10.1103/PhysRevLett.82.4168",
    journal = "Phys. Rev. Lett.",
    volume = "82",
    pages = "4168",
    year = "1999"
}

@article{Kawasaki:2000en,
    author = "Kawasaki, M. and Kohri, Kazunori and Sugiyama, Naoshi",
    title = "{MeV scale reheating temperature and thermalization of neutrino background}",
    eprint = "astro-ph/0002127",
    archivePrefix = "arXiv",
    doi = "10.1103/PhysRevD.62.023506",
    journal = "Phys. Rev. D",
    volume = "62",
    pages = "023506",
    year = "2000"
}

@article{Hannestad:2004px,
    author = "Hannestad, Steen",
    title = "{What is the lowest possible reheating temperature?}",
    eprint = "astro-ph/0403291",
    archivePrefix = "arXiv",
    doi = "10.1103/PhysRevD.70.043506",
    journal = "Phys. Rev. D",
    volume = "70",
    pages = "043506",
    year = "2004"
}

@article{Hasegawa:2019jsa,
    author = "Hasegawa, Takuya and Hiroshima, Nagisa and Kohri, Kazunori and Hansen, Rasmus S. L. and Tram, Thomas and Hannestad, Steen",
    title = "{MeV-scale reheating temperature and thermalization of oscillating neutrinos by radiative and hadronic decays of massive particles}",
    eprint = "1908.10189",
    archivePrefix = "arXiv",
    primaryClass = "hep-ph",
    reportNumber = "KEK-TH-2149, KEK-Cosmo-242, RIKEN-iTHEMS-Report-19, IPMU19-0120",
    doi = "10.1088/1475-7516/2019/12/012",
    journal = "JCAP",
    volume = "12",
    pages = "012",
    year = "2019"
}

@article{Kane:2015jia,
    author = "Kane, Gordon and Sinha, Kuver and Watson, Scott",
    title = "{Cosmological Moduli and the Post-Inflationary Universe: A Critical Review}",
    eprint = "1502.07746",
    archivePrefix = "arXiv",
    primaryClass = "hep-th",
    doi = "10.1142/S0218271815300220",
    journal = "Int. J. Mod. Phys. D",
    volume = "24",
    number = "08",
    pages = "1530022",
    year = "2015"
}

@article{Murayama:2025thw,
    author = {Murayama, Hitoshi and Noether, Bea and Sch{\"u}tte-Engel, Jan},
    title = "{Observing leptogenesis in action with gravitational waves}",
    eprint = "2506.15772",
    archivePrefix = "arXiv",
    primaryClass = "hep-ph",
    reportNumber = "RIKEN-iTHEMS-Report-25",
    doi = "10.1088/1475-7516/2025/12/027",
    journal = "JCAP",
    volume = "12",
    pages = "027",
    year = "2025"
}

@article{Chianese:2025mll,
    author = "Chianese, Marco and Dom{\`e}nech, Guillem and Papanikolaou, Theodoros and Samanta, Rome and Saviano, Ninetta",
    title = "{Induced gravitational waves as cosmic tracers of leptogenesis}",
    eprint = "2504.20135",
    archivePrefix = "arXiv",
    primaryClass = "hep-ph",
    doi = "10.1088/1475-7516/2026/08/021",
    journal = "JCAP",
    volume = "08",
    pages = "021",
    year = "2026"
}

@article{Chianese:2024gee,
    author = "Chianese, Marco and Datta, Satyabrata and Miele, Gennaro and Samanta, Rome and Saviano, Ninetta",
    title = "{Probing flavored regimes of leptogenesis with gravitational waves from cosmic strings}",
    eprint = "2406.01231",
    archivePrefix = "arXiv",
    primaryClass = "hep-ph",
    doi = "10.1103/PhysRevD.111.L041305",
    journal = "Phys. Rev. D",
    volume = "111",
    number = "4",
    pages = "L041305",
    year = "2025"
}

@article{Kohri:2018awv,
    author = "Kohri, Kazunori and Terada, Takahiro",
    title = "{Semianalytic calculation of gravitational wave spectrum nonlinearly induced from primordial curvature perturbations}",
    eprint = "1804.08577",
    archivePrefix = "arXiv",
    primaryClass = "gr-qc",
    doi = "10.1103/PhysRevD.97.123532",
    journal = "Phys. Rev. D",
    volume = "97",
    number = "12",
    pages = "123532",
    year = "2018"
}

@article{Press:1973iz,
    author = "Press, William H. and Schechter, Paul",
    title = "{Formation of galaxies and clusters of galaxies by selfsimilar gravitational condensation}",
    doi = "10.1086/152650",
    journal = "Astrophys. J.",
    volume = "187",
    pages = "425--438",
    year = "1974"
}

@article{Gunn:1972sv,
    author = "Gunn, James E. and Gott, III, J. Richard",
    title = "{On the Infall of Matter into Clusters of Galaxies and Some Effects on Their Evolution}",
    doi = "10.1086/151605",
    journal = "Astrophys. J.",
    volume = "176",
    pages = "1--19",
    year = "1972"
}

@book{Baumann:2022mni,
    author = "Baumann, Daniel",
    title = "{Cosmology}",
    doi = "10.1017/9781108937092",
    isbn = "978-1-108-93709-2, 978-1-108-83807-8",
    publisher = "Cambridge University Press",
    month = "7",
    year = "2022"
}

@article{Inomata:2019ivs,
    author = "Inomata, Keisuke and Kohri, Kazunori and Nakama, Tomohiro and Terada, Takahiro",
    title = "{Enhancement of Gravitational Waves Induced by Scalar Perturbations due to a Sudden Transition from an Early Matter Era to the Radiation Era}",
    eprint = "1904.12879",
    archivePrefix = "arXiv",
    primaryClass = "astro-ph.CO",
    reportNumber = "IPMU 19-0067, KEK-TH-2122, KEK-Cosmo-237",
    doi = "10.1103/PhysRevD.100.043532",
    journal = "Phys. Rev. D",
    volume = "100",
    pages = "043532",
    year = "2019",
    note = "[Erratum: Phys.Rev.D 108, 049901 (2023)]"
}

@article{Inomata:2019zqy,
    author = "Inomata, Keisuke and Kohri, Kazunori and Nakama, Tomohiro and Terada, Takahiro",
    title = "{Gravitational Waves Induced by Scalar Perturbations during a Gradual Transition from an Early Matter Era to the Radiation Era}",
    eprint = "1904.12878",
    archivePrefix = "arXiv",
    primaryClass = "astro-ph.CO",
    doi = "10.1088/1475-7516/2019/10/071",
    journal = "JCAP",
    volume = "10",
    pages = "071",
    year = "2019",
    note = "[Erratum: JCAP 08, E01 (2023)]"
}

@article{Domenech:2021ztg,
    author = "Dom{\`e}nech, Guillem",
    title = "{Scalar Induced Gravitational Waves Review}",
    eprint = "2109.01398",
    archivePrefix = "arXiv",
    primaryClass = "gr-qc",
    doi = "10.3390/universe7110398",
    journal = "Universe",
    volume = "7",
    number = "11",
    pages = "398",
    year = "2021"
}

@article{Ananda:2006af,
    author = "Ananda, Kishore N. and Clarkson, Chris and Wands, David",
    title = "{The Cosmological gravitational wave background from primordial density perturbations}",
    eprint = "gr-qc/0612013",
    archivePrefix = "arXiv",
    doi = "10.1103/PhysRevD.75.123518",
    journal = "Phys. Rev. D",
    volume = "75",
    pages = "123518",
    year = "2007"
}

@article{Baumann:2007zm,
    author = "Baumann, Daniel and Steinhardt, Paul J. and Takahashi, Keitaro and Ichiki, Kiyotomo",
    title = "{Gravitational Wave Spectrum Induced by Primordial Scalar Perturbations}",
    eprint = "hep-th/0703290",
    archivePrefix = "arXiv",
    doi = "10.1103/PhysRevD.76.084019",
    journal = "Phys. Rev. D",
    volume = "76",
    pages = "084019",
    year = "2007"
}

@article{Inomata:2020lmk,
    author = "Inomata, Keisuke and Kawasaki, Masahiro and Mukaida, Kyohei and Terada, Takahiro and Yanagida, Tsutomu T.",
    title = "{Gravitational Wave Production right after a Primordial Black Hole Evaporation}",
    eprint = "2003.10455",
    archivePrefix = "arXiv",
    primaryClass = "astro-ph.CO",
    doi = "10.1103/PhysRevD.101.123533",
    journal = "Phys. Rev. D",
    volume = "101",
    number = "12",
    pages = "123533",
    year = "2020"
}

@article{Ozsoy:2023ryl,
    author = {{\"O}zsoy, Ogan and Tasinato, Gianmassimo},
    title = "{Inflation and Primordial Black Holes}",
    eprint = "2301.03600",
    archivePrefix = "arXiv",
    primaryClass = "astro-ph.CO",
    doi = "10.3390/universe9050203",
    journal = "Universe",
    volume = "9",
    number = "5",
    pages = "203",
    year = "2023"
}

@article{Schmitz:2020syl,
    author = "Schmitz, Kai",
    title = "{New Sensitivity Curves for Gravitational-Wave Signals from Cosmological Phase Transitions}",
    eprint = "2002.04615",
    archivePrefix = "arXiv",
    primaryClass = "hep-ph",
    reportNumber = "CERN-TH-2020-018",
    doi = "10.1007/JHEP01(2021)097",
    journal = "JHEP",
    volume = "01",
    pages = "097",
    year = "2021"
}

@article{Thrane:2013oya,
    author = "Thrane, Eric and Romano, Joseph D.",
    title = "{Sensitivity curves for searches for gravitational-wave backgrounds}",
    eprint = "1310.5300",
    archivePrefix = "arXiv",
    primaryClass = "astro-ph.IM",
    doi = "10.1103/PhysRevD.88.124032",
    journal = "Phys. Rev. D",
    volume = "88",
    number = "12",
    pages = "124032",
    year = "2013"
}

@misc{Lozanov:2019jxc,
    author = "Lozanov, Kaloian D.",
    title = "{Lectures on Reheating after Inflation}",
    eprint = "1907.04402",
    archivePrefix = "arXiv",
    primaryClass = "astro-ph.CO",
    month = "7",
    year = "2019"
}

@article{Buchmuller:2012wn,
    author = "Buchmuller, Wilfried and Domcke, Valerie and Schmitz, Kai",
    title = "{Spontaneous B-L Breaking as the Origin of the Hot Early Universe}",
    eprint = "1202.6679",
    archivePrefix = "arXiv",
    primaryClass = "hep-ph",
    reportNumber = "DESY-11-174",
    doi = "10.1016/j.nuclphysb.2012.05.001",
    journal = "Nucl. Phys. B",
    volume = "862",
    pages = "587--632",
    year = "2012"
}

@book{Lozanov:2020zmy,
    author = "Lozanov, Kaloian",
    title = "{Reheating After Inflation}",
    doi = "10.1007/978-3-030-56810-8",
    isbn = "978-3-030-56809-2, 978-3-030-56810-8",
    publisher = "Springer",
    series = "SpringerBriefs in Physics",
    month = "9",
    year = "2020"
}

@article{Lidsey:2001nj,
    author = "Lidsey, James E. and Matos, Tonatiuh and Urena-Lopez, L. Arturo",
    title = "{The Inflaton field as selfinteracting dark matter in the brane world scenario}",
    eprint = "astro-ph/0111292",
    archivePrefix = "arXiv",
    reportNumber = "CINVESTAV-FIS-C25",
    doi = "10.1103/PhysRevD.66.023514",
    journal = "Phys. Rev. D",
    volume = "66",
    pages = "023514",
    year = "2002"
}

@article{Hidalgo:2011fj,
    author = "Hidalgo, J. C. and Urena-Lopez, L. Arturo and Liddle, Andrew R.",
    title = "{Unification models with reheating via Primordial Black Holes}",
    eprint = "1107.5669",
    archivePrefix = "arXiv",
    primaryClass = "astro-ph.CO",
    doi = "10.1103/PhysRevD.85.044055",
    journal = "Phys. Rev. D",
    volume = "85",
    pages = "044055",
    year = "2012"
}

@article{Jedamzik:2010hq,
    author = "Jedamzik, Karsten and Lemoine, Martin and Martin, Jerome",
    title = "{Generation of gravitational waves during early structure formation between cosmic inflation and reheating}",
    eprint = "1002.3278",
    archivePrefix = "arXiv",
    primaryClass = "astro-ph.CO",
    doi = "10.1088/1475-7516/2010/04/021",
    journal = "JCAP",
    volume = "04",
    pages = "021",
    year = "2010"
}

@article{Papanikolaou:2020qtd,
    author = "Papanikolaou, Theodoros and Vennin, Vincent and Langlois, David",
    title = "{Gravitational waves from a universe filled with primordial black holes}",
    eprint = "2010.11573",
    archivePrefix = "arXiv",
    primaryClass = "astro-ph.CO",
    doi = "10.1088/1475-7516/2021/03/053",
    journal = "JCAP",
    volume = "03",
    pages = "053",
    year = "2021"
}

@article{Eggemeier:2022gyo,
    author = "Eggemeier, Benedikt and Niemeyer, Jens C. and Jedamzik, Karsten and Easther, Richard",
    title = "{Stochastic gravitational waves from postinflationary structure formation}",
    eprint = "2212.00425",
    archivePrefix = "arXiv",
    primaryClass = "astro-ph.CO",
    doi = "10.1103/PhysRevD.107.043503",
    journal = "Phys. Rev. D",
    volume = "107",
    number = "4",
    pages = "043503",
    year = "2023"
}

@article{Dalianis:2020gup,
    author = "Dalianis, Ioannis and Kouvaris, Chris",
    title = "{Gravitational waves from density perturbations in an early matter domination era}",
    eprint = "2012.09255",
    archivePrefix = "arXiv",
    primaryClass = "astro-ph.CO",
    doi = "10.1088/1475-7516/2021/07/046",
    journal = "JCAP",
    volume = "07",
    pages = "046",
    year = "2021"
}

@article{Tomita:1967wkp,
    author = "Tomita, Kenji",
    title = "{Non-Linear Theory of Gravitational Instability in the Expanding Universe}",
    doi = "10.1143/PTP.37.831",
    journal = "Prog. Theor. Phys.",
    volume = "37",
    number = "5",
    pages = "831--846",
    year = "1967"
}

@article{Matarrese:1992rp,
    author = "Matarrese, Sabino and Pantano, Ornella and Saez, Diego",
    title = "{A General relativistic approach to the nonlinear evolution of collisionless matter}",
    reportNumber = "DFPD-92-A-39",
    doi = "10.1103/PhysRevD.47.1311",
    journal = "Phys. Rev. D",
    volume = "47",
    pages = "1311--1323",
    year = "1993"
}

@article{Baumann:2010tm,
    author = "Baumann, Daniel and Nicolis, Alberto and Senatore, Leonardo and Zaldarriaga, Matias",
    title = "{Cosmological Non-Linearities as an Effective Fluid}",
    eprint = "1004.2488",
    archivePrefix = "arXiv",
    primaryClass = "astro-ph.CO",
    doi = "10.1088/1475-7516/2012/07/051",
    journal = "JCAP",
    volume = "07",
    pages = "051",
    year = "2012"
}

@article{Carrasco:2012cv,
    author = "Carrasco, John Joseph M. and Hertzberg, Mark P. and Senatore, Leonardo",
    title = "{The Effective Field Theory of Cosmological Large Scale Structures}",
    eprint = "1206.2926",
    archivePrefix = "arXiv",
    primaryClass = "astro-ph.CO",
    doi = "10.1007/JHEP09(2012)082",
    journal = "JHEP",
    volume = "09",
    pages = "082",
    year = "2012"
}

@article{Domenech:2025ccu,
    author = "Dom{\`e}nech, Guillem and Pi, Shi and Wang, Ao",
    title = "{Observable Gravitational Wave Strain at Second Order}",
    eprint = "2512.15704",
    archivePrefix = "arXiv",
    primaryClass = "gr-qc",
    doi = "10.1103/pwbs-xwrh",
    journal = "Phys. Rev. Lett.",
    volume = "136",
    number = "22",
    pages = "221402",
    year = "2026"
}

@article{Dalianis:2024kjr,
    author = "Dalianis, Ioannis and Kouvaris, Chris",
    title = "{Gravitational waves from collapse of pressureless matter in the early universe}",
    eprint = "2403.15126",
    archivePrefix = "arXiv",
    primaryClass = "astro-ph.CO",
    doi = "10.1088/1475-7516/2024/10/006",
    journal = "JCAP",
    volume = "10",
    pages = "006",
    year = "2024"
}

@article{Fernandez:2023ddy,
    author = "Fernandez, Nicolas and Foster, Joshua W. and Lillard, Benjamin and Shelton, Jessie",
    title = "{Stochastic Gravitational Waves from Early Structure Formation}",
    eprint = "2312.12499",
    archivePrefix = "arXiv",
    primaryClass = "hep-ph",
    doi = "10.1103/PhysRevLett.133.111002",
    journal = "Phys. Rev. Lett.",
    volume = "133",
    number = "11",
    pages = "111002",
    year = "2024"
}

@article{Escriva:2026blk,
    author = "Escriv{\`a}, Albert and Harada, Tomohiro and Kohri, Kazunori and Terada, Takahiro and Yoo, Chul-Moon",
    title = "{Gravitational wave emission from nonspherical collapse in an early matter-dominated era using N-body simulations}",
    eprint = "2605.04487",
    archivePrefix = "arXiv",
    primaryClass = "astro-ph.CO",
    reportNumber = "NU-QG-17, RUP-26-8, KEK-TH-2833, KEK-Cosmo-0420",
    doi = "10.1088/1475-7516/2026/10/017",
    journal = "JCAP",
    volume = "10",
    pages = "017",
    year = "2026"
}

@article{Bardeen:1985tr,
    author = "Bardeen, J. M. and Bond, J. R. and Kaiser, N. and Szalay, A. S.",
    title = "{The Statistics of Peaks of Gaussian Random Fields}",
    doi = "10.1086/164143",
    journal = "Astrophys. J.",
    volume = "304",
    pages = "15--61",
    year = "1986"
}

@article{Zeldovich:1969sb,
    author = "Zel'dovich, Ya. B.",
    title = "{Gravitational instability: An Approximate theory for large density perturbations}",
    journal = "Astron. Astrophys.",
    volume = "5",
    pages = "84--89",
    year = "1970"
}

@article{Espinosa:2018eve,
    author = "Espinosa, J. R. and Racco, D. and Riotto, A.",
    title = "{A Cosmological Signature of the SM Higgs Instability: Gravitational Waves}",
    eprint = "1804.07732",
    archivePrefix = "arXiv",
    primaryClass = "hep-ph",
    doi = "10.1088/1475-7516/2018/09/012",
    journal = "JCAP",
    volume = "09",
    pages = "012",
    year = "2018"
}

@article{Starobinsky:1979ty,
    author = "Starobinsky, Alexei A.",
    editor = "Khalatnikov, I. M. and Mineev, V. P.",
    title = "{Spectrum of relict gravitational radiation and the early state of the universe}",
    journal = "JETP Lett.",
    volume = "30",
    pages = "682--685",
    year = "1979"
}

@article{Sato:1981qmu,
    author = "Sato, Katsuhiko",
    title = "{First-order phase transition of a vacuum and the expansion of the Universe}",
    doi = "10.1093/mnras/195.3.467",
    journal = "Mon. Not. Roy. Astron. Soc.",
    volume = "195",
    number = "3",
    pages = "467--479",
    year = "1981"
}

@article{Guth:1980zm,
    author = "Guth, Alan H.",
    editor = "Fang, Li-Zhi and Ruffini, R.",
    title = "{The Inflationary Universe: A Possible Solution to the Horizon and Flatness Problems}",
    reportNumber = "SLAC-PUB-2576",
    doi = "10.1103/PhysRevD.23.347",
    journal = "Phys. Rev. D",
    volume = "23",
    pages = "347--356",
    year = "1981"
}

@article{Linde:1981mu,
    author = "Linde, Andrei D.",
    editor = "Fang, Li-Zhi and Ruffini, R.",
    title = "{A New Inflationary Universe Scenario: A Possible Solution of the Horizon, Flatness, Homogeneity, Isotropy and Primordial Monopole Problems}",
    reportNumber = "LEBEDEV-81-229",
    doi = "10.1016/0370-2693(82)91219-9",
    journal = "Phys. Lett. B",
    volume = "108",
    pages = "389--393",
    year = "1982"
}

@article{Matarrese:1997ay,
    author = "Matarrese, Sabino and Mollerach, Silvia and Bruni, Marco",
    title = "{Second order perturbations of the Einstein-de Sitter universe}",
    eprint = "astro-ph/9707278",
    archivePrefix = "arXiv",
    doi = "10.1103/PhysRevD.58.043504",
    journal = "Phys. Rev. D",
    volume = "58",
    pages = "043504",
    year = "1998"
}

@article{Planck:2018jri,
    author = "Akrami, Y. and others",
    collaboration = "Planck",
    title = "{Planck 2018 results. X. Constraints on inflation}",
    eprint = "1807.06211",
    archivePrefix = "arXiv",
    primaryClass = "astro-ph.CO",
    doi = "10.1051/0004-6361/201833887",
    journal = "Astron. Astrophys.",
    volume = "641",
    pages = "A10",
    year = "2020"
}

@article{Planck:2018vyg,
    author = "Aghanim, N. and others",
    collaboration = "Planck",
    title = "{Planck 2018 results. VI. Cosmological parameters}",
    eprint = "1807.06209",
    archivePrefix = "arXiv",
    primaryClass = "astro-ph.CO",
    doi = "10.1051/0004-6361/201833910",
    journal = "Astron. Astrophys.",
    volume = "641",
    pages = "A6",
    year = "2020",
    note = "[Erratum: Astron.Astrophys. 652, C4 (2021)]"
}

@article{Domenech:2020ssp,
    author = "Dom{\`e}nech, Guillem and Lin, Chunshan and Sasaki, Misao",
    title = "{Gravitational wave constraints on the primordial black hole dominated early universe}",
    eprint = "2012.08151",
    archivePrefix = "arXiv",
    primaryClass = "gr-qc",
    reportNumber = "YITP-20-156",
    doi = "10.1088/1475-7516/2021/04/062",
    journal = "JCAP",
    volume = "04",
    pages = "062",
    year = "2021",
    note = "[Erratum: JCAP 11, E01 (2021)]"
}

@article{Inomata:2025wiv,
    author = "Inomata, Keisuke and Kohri, Kazunori and Terada, Takahiro",
    title = "{Poltergeist mechanism: Enhancement of scalar-induced gravitational waves with early matter-dominated era}",
    eprint = "2511.07266",
    archivePrefix = "arXiv",
    primaryClass = "astro-ph.CO",
    reportNumber = "KEK-TH-2781, KEK-Cosmo-0400",
    doi = "10.1103/ddx9-p8rm",
    journal = "Rev. Mod. Phys.",
    volume = "98",
    number = "4",
    pages = "045001",
    year = "2026"
}

@article{Copeland:1995fq,
    author = "Copeland, Edmund J. and Gleiser, M. and Muller, H. -R.",
    title = "{Oscillons: Resonant configurations during bubble collapse}",
    eprint = "hep-ph/9503217",
    archivePrefix = "arXiv",
    reportNumber = "SUSX-TH-95-3-3, FERMILAB-PUB-95-021-A, DART-HEP-95-01",
    doi = "10.1103/PhysRevD.52.1920",
    journal = "Phys. Rev. D",
    volume = "52",
    pages = "1920--1933",
    year = "1995"
}

@article{Kasuya:2002zs,
    author = "Kasuya, S. and Kawasaki, M. and Takahashi, Fuminobu",
    title = "{I-balls}",
    eprint = "hep-ph/0209358",
    archivePrefix = "arXiv",
    doi = "10.1016/S0370-2693(03)00344-7",
    journal = "Phys. Lett. B",
    volume = "559",
    pages = "99--106",
    year = "2003"
}

@article{Amin:2010jq,
    author = "Amin, Mustafa A. and Shirokoff, David",
    title = "{Flat-top oscillons in an expanding universe}",
    eprint = "1002.3380",
    archivePrefix = "arXiv",
    primaryClass = "astro-ph.CO",
    doi = "10.1103/PhysRevD.81.085045",
    journal = "Phys. Rev. D",
    volume = "81",
    pages = "085045",
    year = "2010"
}

@article{Amin:2011hj,
    author = "Amin, Mustafa A. and Easther, Richard and Finkel, Hal and Flauger, Raphael and Hertzberg, Mark P.",
    title = "{Oscillons After Inflation}",
    eprint = "1106.3335",
    archivePrefix = "arXiv",
    primaryClass = "astro-ph.CO",
    doi = "10.1103/PhysRevLett.108.241302",
    journal = "Phys. Rev. Lett.",
    volume = "108",
    pages = "241302",
    year = "2012"
}

@article{Lozanov:2026dgu,
    author = {Lozanov, Kaloian D. and Sasaki, Misao and Tr{\"a}nkle, Jan},
    title = "{Constraining the inflaton potential with gravitational waves from oscillons}",
    eprint = "2601.11360",
    archivePrefix = "arXiv",
    primaryClass = "astro-ph.CO",
    reportNumber = "YITP-26-06",
    doi = "10.1103/p16t-xz3k",
    journal = "Phys. Rev. D",
    volume = "113",
    number = "12",
    pages = "123507",
    year = "2026"
}

@article{Allahverdi:2020bys,
    author = "Allahverdi, Rouzbeh and others",
    title = "{The First Three Seconds: a Review of Possible Expansion Histories of the Early Universe}",
    eprint = "2006.16182",
    archivePrefix = "arXiv",
    primaryClass = "astro-ph.CO",
    doi = "10.21105/astro.2006.16182",
    journal = "Open J. Astrophys.",
    volume = "4",
    pages = "1",
    year = "2021"
}

@article{Carr:1975qj,
    author = "Carr, Bernard J.",
    title = "{The Primordial black hole mass spectrum}",
    doi = "10.1086/153853",
    journal = "Astrophys. J.",
    volume = "201",
    pages = "1--19",
    year = "1975"
}

@article{Crowder:2005nr,
    author = "Crowder, Jeff and Cornish, Neil J.",
    title = "{Beyond LISA: Exploring future gravitational wave missions}",
    eprint = "gr-qc/0506015",
    archivePrefix = "arXiv",
    doi = "10.1103/PhysRevD.72.083005",
    journal = "Phys. Rev. D",
    volume = "72",
    pages = "083005",
    year = "2005"
}

@book{Maggiore:2007ulw,
  author    = {Maggiore, Michele},
  title     = {{Gravitational Waves. Vol. 1: Theory and Experiments}},
  publisher = {Oxford University Press},
  year      = {2007},
  isbn      = {978-0-19-857074-5, 978-0-19-852074-0},
  doi       = {10.1093/acprof:oso/9780198570745.001.0001}
}

@article{Doroshkevich:1970,
  author  = {Doroshkevich, A. G.},
  title   = {{Spatial structure of perturbations and origin of galactic rotation in fluctuation theory}},
  journal = {Astrophysics},
  volume  = {6},
  pages   = {320--330},
  year    = {1970},
  doi     = {10.1007/BF01001625}
}

@article{Peacock:1996ci,
  author        = {Peacock, J. A. and Dodds, S. J.},
  title         = {{Nonlinear evolution of cosmological power spectra}},
  journal       = {Mon. Not. Roy. Astron. Soc.},
  volume        = {280},
  pages         = {L19},
  year          = {1996},
  eprint        = {astro-ph/9603031},
  archivePrefix = {arXiv},
  primaryClass  = {astro-ph},
  doi           = {10.1093/mnras/280.3.L19}
}

@article{Cicoli:2023opf,
    author = "Cicoli, Michele and Conlon, Joseph P. and Maharana, Anshuman and Parameswaran, Susha and Quevedo, Fernando and Zavala, Ivonne",
    title = "{String cosmology: From the early universe to today}",
    eprint = "2303.04819",
    archivePrefix = "arXiv",
    primaryClass = "hep-th",
    doi = "10.1016/j.physrep.2024.01.002",
    journal = "Phys. Rept.",
    volume = "1059",
    pages = "1--155",
    year = "2024"
}

@article{Punturo:2010zz,
    author = "Punturo, M. and others",
    editor = "Ricci, Fulvio",
    title = "{The Einstein Telescope: A third-generation gravitational wave observatory}",
    doi = "10.1088/0264-9381/27/19/194002",
    journal = "Class. Quant. Grav.",
    volume = "27",
    pages = "194002",
    year = "2010"
}

@article{LIGOScientific:2014pky,
    author = "Aasi, J. and others",
    collaboration = "LIGO Scientific",
    title = "{Advanced LIGO}",
    eprint = "1411.4547",
    archivePrefix = "arXiv",
    primaryClass = "gr-qc",
    doi = "10.1088/0264-9381/32/7/074001",
    journal = "Class. Quant. Grav.",
    volume = "32",
    pages = "074001",
    year = "2015"
}

@article{Janssen:2014dka,
    author = "Janssen, Gemma and others",
    editor = "Bourke, Tyler L. and others",
    title = "{Gravitational wave astronomy with the SKA}",
    eprint = "1501.00127",
    archivePrefix = "arXiv",
    primaryClass = "astro-ph.IM",
    doi = "10.22323/1.215.0037",
    journal = "PoS",
    volume = "AASKA14",
    pages = "037",
    year = "2015"
}

@article{Reitze:2019iox,
    author = "Reitze, David and others",
    title = "{Cosmic Explorer: The U.S. Contribution to Gravitational-Wave Astronomy beyond LIGO}",
    eprint = "1907.04833",
    archivePrefix = "arXiv",
    primaryClass = "astro-ph.IM",
    reportNumber = "LIGO-P1900316",
    journal = "Bull. Am. Astron. Soc.",
    volume = "51",
    number = "7",
    pages = "035",
    year = "2019"
}

@article{AEDGE:2019nxb,
    author = "El-Neaj, Yousef Abou and others",
    collaboration = "AEDGE",
    title = "{AEDGE: Atomic Experiment for Dark Matter and Gravity Exploration in Space}",
    eprint = "1908.00802",
    archivePrefix = "arXiv",
    primaryClass = "gr-qc",
    reportNumber = "KCL-PH-TH/2019-65, CERN-TH-2019-126",
    doi = "10.1140/epjqt/s40507-020-0080-0",
    journal = "EPJ Quant. Technol.",
    volume = "7",
    pages = "6",
    year = "2020"
}

@article{Badurina:2019hst,
    author = "Badurina, L. and others",
    title = "{AION: An Atom Interferometer Observatory and Network}",
    eprint = "1911.11755",
    archivePrefix = "arXiv",
    primaryClass = "astro-ph.CO",
    reportNumber = "AION-2019-001, CERN-TH-2019-199",
    doi = "10.1088/1475-7516/2020/05/011",
    journal = "JCAP",
    volume = "05",
    pages = "011",
    year = "2020"
}

@article{Sesana:2019vho,
    author = "Sesana, Alberto and others",
    title = "{Unveiling the gravitational universe at $\mu$-Hz frequencies}",
    eprint = "1908.11391",
    archivePrefix = "arXiv",
    primaryClass = "astro-ph.IM",
    doi = "10.1007/s10686-021-09709-9",
    journal = "Exper. Astron.",
    volume = "51",
    number = "3",
    pages = "1333--1383",
    year = "2021"
}

@article{Garcia-Bellido:2021zgu,
    author = "Garcia-Bellido, Juan and Murayama, Hitoshi and White, Graham",
    title = "{Exploring the early Universe with Gaia and Theia}",
    eprint = "2104.04778",
    archivePrefix = "arXiv",
    primaryClass = "hep-ph",
    reportNumber = "IFT-UAM/CSIC-2021-038",
    doi = "10.1088/1475-7516/2021/12/023",
    journal = "JCAP",
    volume = "12",
    number = "12",
    pages = "023",
    year = "2021"
}

@article{KAGRA:2021kbb,
    author = "Abbott, R. and others",
    collaboration = "KAGRA, Virgo, LIGO Scientific",
    title = "{Upper limits on the isotropic gravitational-wave background from Advanced LIGO and Advanced Virgo{\textquoteright}s third observing run}",
    eprint = "2101.12130",
    archivePrefix = "arXiv",
    primaryClass = "gr-qc",
    reportNumber = "LIGO-DCC-P2000314",
    doi = "10.1103/PhysRevD.104.022004",
    journal = "Phys. Rev. D",
    volume = "104",
    number = "2",
    pages = "022004",
    year = "2021"
}

@article{Blas:2021mqw,
    author = "Blas, Diego and Jenkins, Alexander C.",
    title = "{Bridging the {\ensuremath{\mu}}Hz Gap in the Gravitational-Wave Landscape with Binary Resonances}",
    eprint = "2107.04601",
    archivePrefix = "arXiv",
    primaryClass = "astro-ph.CO",
    reportNumber = "KCL-PH-TH/2021-33",
    doi = "10.1103/PhysRevLett.128.101103",
    journal = "Phys. Rev. Lett.",
    volume = "128",
    number = "10",
    pages = "101103",
    year = "2022"
}

@article{LISACosmologyWorkingGroup:2022jok,
    author = "Auclair, Pierre and others",
    collaboration = "LISA Cosmology Working Group",
    title = "{Cosmology with the Laser Interferometer Space Antenna}",
    eprint = "2204.05434",
    archivePrefix = "arXiv",
    primaryClass = "astro-ph.CO",
    reportNumber = "LISA CosWG-22-03, FERMILAB-PUB-22-349-SCD",
    doi = "10.1007/s41114-023-00045-2",
    journal = "Living Rev. Rel.",
    volume = "26",
    number = "1",
    pages = "5",
    year = "2023"
}

@article{NANOGrav:2023hvm,
    author = "Afzal, Adeela and others",
    collaboration = "NANOGrav",
    title = "{The NANOGrav 15 yr Data Set: Search for Signals from New Physics}",
    eprint = "2306.16219",
    archivePrefix = "arXiv",
    primaryClass = "astro-ph.HE",
    reportNumber = "FERMILAB-PUB-23-589-T",
    doi = "10.3847/2041-8213/acdc91",
    journal = "Astrophys. J. Lett.",
    volume = "951",
    number = "1",
    pages = "L11",
    year = "2023",
    note = "[Erratum: Astrophys.J.Lett. 971, L27 (2024), Erratum: Astrophys.J. 971, L27 (2024)]"
}

@article{Pearce:2023kxp,
    author = "Pearce, Matthew and Pearce, Lauren and White, Graham and Balazs, Csaba",
    title = "{Gravitational wave signals from early matter domination: interpolating between fast and slow transitions}",
    eprint = "2311.12340",
    archivePrefix = "arXiv",
    primaryClass = "astro-ph.CO",
    doi = "10.1088/1475-7516/2024/06/021",
    journal = "JCAP",
    volume = "06",
    pages = "021",
    year = "2024"
}

@misc{He:2026neq,
    author = "He, Xin-Chen and Ma, Xiao-Han and Sasaki, Misao and Takhistov, Volodymyr",
    title = "{Universal Suppression of Gravitational Waves from Black Hole Evaporation Dynamics}",
    eprint = "2606.09804",
    archivePrefix = "arXiv",
    primaryClass = "astro-ph.CO",
    reportNumber = "YITP-26-58, KEK-QUP-2026-0010, KEK-TH-2844",
    month = "6",
    year = "2026"
}

@misc{Gouttenoire:2026pmp,
    author = "Gouttenoire, Yann and Leister, Nicholas and Schwaller, Pedro",
    title = "{Gravitational Waves from Black Hole Reheating: The Scalar-Induced Component}",
    eprint = "2605.21474",
    archivePrefix = "arXiv",
    primaryClass = "hep-ph",
    reportNumber = "MITP-26-024",
    month = "5",
    year = "2026"
}

@article{Gouttenoire:2026pem,
    author = "Gouttenoire, Yann and Leister, Nicholas and Schwaller, Pedro",
    title = "{Reduced Gravitational Wave Signal Reopens the Ultralight Primordial Black Hole Window}",
    eprint = "2605.21477",
    archivePrefix = "arXiv",
    primaryClass = "hep-ph",
    reportNumber = "MITP-26-023",
    doi = "10.1103/bgv1-lpq7",
    journal = "Phys. Rev. Lett.",
    volume = "137",
    number = "18",
    pages = "181002",
    year = "2026"
}

@article{Domenech:2024wao,
    author = {Dom{\`e}nech, Guillem and Tr{\"a}nkle, Jan},
    title = "{From formation to evaporation: Induced gravitational wave probes of the primordial black hole reheating scenario}",
    eprint = "2409.12125",
    archivePrefix = "arXiv",
    primaryClass = "gr-qc",
    doi = "10.1103/PhysRevD.111.063528",
    journal = "Phys. Rev. D",
    volume = "111",
    number = "6",
    pages = "063528",
    year = "2025"
}

@article{Kawasaki:2023rfx,
    author = "Kawasaki, Masahiro and Murai, Kai",
    title = "{Enhancement of gravitational waves at Q-ball decay including non-linear density perturbations}",
    eprint = "2308.13134",
    archivePrefix = "arXiv",
    primaryClass = "astro-ph.CO",
    reportNumber = "TU-1208",
    doi = "10.1088/1475-7516/2024/01/050",
    journal = "JCAP",
    volume = "01",
    pages = "050",
    year = "2024"
}

@article{Bertschinger:1985pd,
    author = "Bertschinger, Edmund",
    title = "{Self-similar secondary infall and accretion in an Einstein-de Sitter universe}",
    doi = "10.1086/191028",
    journal = "Astrophys. J. Suppl.",
    volume = "58",
    pages = "39--66",
    year = "1985"
}

@article{Fillmore:1984wk,
    author = "Fillmore, J. A. and Goldreich, P.",
    title = "{Self-similar gravitational collapse in an expanding universe}",
    doi = "10.1086/162070",
    journal = "Astrophys. J.",
    volume = "281",
    pages = "1--8",
    year = "1984"
}

@article{Iovino:2025xkq,
    author = "Iovino, Antonio Junior and Perna, Gabriele and Perrone, Davide and Racco, Davide and Riotto, Antonio",
    title = "{Understanding the nature of scalar-induced gravitational waves}",
    eprint = "2509.24774",
    archivePrefix = "arXiv",
    primaryClass = "gr-qc",
    doi = "10.1088/1475-7516/2026/03/001",
    journal = "JCAP",
    volume = "03",
    pages = "001",
    year = "2026"
}

@article{Malik:2008im,
    author = "Malik, Karim A. and Wands, David",
    title = "{Cosmological perturbations}",
    eprint = "0809.4944",
    archivePrefix = "arXiv",
    primaryClass = "astro-ph",
    doi = "10.1016/j.physrep.2009.03.001",
    journal = "Phys. Rept.",
    volume = "475",
    pages = "1--51",
    year = "2009"
}

\appendix
\onecolumngrid
\fontsize{11}{13}\selectfont

\makeatletter
\long\def\@makecaption#1#2{%
  \vskip\abovecaptionskip
  \parbox{\hsize}{%
    \fontsize{10.5}{12.5}\selectfont % <-- increase caption size
    \justifying
    #1.\ #2%
  }%
  \vskip\belowcaptionskip
}
\makeatother

\clearpage

\vspace{1cm}
\begin{center}
\textbf{\large Supplemental Material for ``Gravitational Waves from an Early Matter Era: Into the Nonlinear Regime''}\\[0.5em]
{\it Guillem Dom\`enech \&  Nicholas Leister}
\end{center}
\vspace{1em}

\titleformat{\section}
{\normalfont\fontsize{12}{14}\bfseries  \centering }{\thesection.}{1em}{}
\titleformat{\subsection}
{\normalfont\fontsize{12}{14}\bfseries \centering}{\thesubsection.}{1em}{}
\titleformat{\subsubsection}
{\normalfont\fontsize{12}{14}\bfseries \centering}{\thesubsubsection)}{1em}{}

\titleformat{\paragraph}
{\normalfont\fontsize{12}{14}\bfseries  }{\thesection:}{1em}{}

 {
 \hypersetup{linkcolor=zima_blue}
 \tableofcontents
 }
\clearpage

\section{Cosmological Perturbation Theory}
\label{app:CPT}
\noindent We work within cosmological perturbation theory and choose Newton gauge:
\begin{equation}
{\rm d}s^2 = a(\eta)^2\left[-(1 + 2\Phi)\,{\rm d}\eta^2 +\left( (1 - 2\Psi)\delta_{ij}+h_{ij}\right) {\rm d}x^i {\rm d}x^j\right].
\end{equation}
Tensor modes obey the classical equation of motion
\begin{equation}
\label{eq:tensorEOM}
h_{ij}''+2\Hcal h_{ij}'-\Delta h_{ij}=\mathcal S_{ij}.
\end{equation}
In the linear SIGW calculation the source is the standard quadratic scalar source,
$\mathcal S_{ij}\equiv \mathcal S_{ij}^{(2)}[\Phi]$. Expressed in terms of the comoving transverse-traceless (TT) anisotropic stress, the source in momentum space reads~\cite{Domenech:2021ztg} 
\begin{equation}
\label{eq:waveeq}
\mathcal S_{ij}^{(2)}[\Phi]\equiv 2\big(8\pi G\,T_{ij}^{(2),\rm TT}-G_{ij}^{(2),\rm TT}\big)
\qquad{\rm with}\qquad
T_{ij}^{(2)}=a^2\rho\,v_iv_j\,,\qquad
G_{ij}^{(2),\rm TT}=-2\left(\partial_i\Phi\,\partial_j\Phi\right)^{\rm TT}\,.
\end{equation}
Projecting onto the polarization tensors, $h_\lambda=e^{ij}_\lambda h_{ij}$ and $\mathcal S_\lambda=e^{ij}_\lambda\mathcal S_{ij}$, the solution is ~\cite{Kohri:2018awv}
\begin{equation}
\label{eq:hGreen}
h_\lambda(\mathbf k,\eta)=\int^{\eta}\!\td\eta_1\,
\frac{a(\eta_1)}{a(\eta)}\,G_k(\eta,\eta_1)\,\mathcal S_\lambda(\mathbf k,\eta_1),
\end{equation}
with $aG_k$ the retarded Green's function of Eq.~\eqref{eq:tensorEOM}. The factor $a(\eta_1)/a(\eta)$ is the redshift of the tensor amplitude between emission and observation. If
\begin{equation}
\left\langle \mathcal S_\lambda(\mathbf k,\eta_1)\mathcal S_\lambda(\mathbf k',\eta_2)\right\rangle
=(2\pi)^3\delta(\mathbf k+\mathbf k')
P_{\mathcal{S}}(k;\eta_1,\eta_2),
\end{equation}
then
\begin{equation}
\label{eq:PhSIGW}
P_h(k,\eta)=\int^\eta\!\td\eta_1\int^\eta\!\td\eta_2\,
\frac{a(\eta_1)\,a(\eta_2)}{a^2(\eta)}\,
G_k(\eta,\eta_1)G_k(\eta,\eta_2)P_\mathcal S(k;\eta_1,\eta_2).
\end{equation}
Equivalently, for subhorizon modes one may convert to energy density through
$\Ogw\simeq \frac{1}{12}\left(\frac{k}{\Hcal}\right)^2 k^3P_h/(2\pi^2)$.

\section{Effective stress and the quadrupole source}
\label{app:effective}
\noindent
Once modes become nonlinear, the perturbative quadratic source $\mathcal S^{(2)}[\Phi]$ should not be evaluated on all modes. We denote tensor momenta by $k$ and scalar ones by $q$. Momentum conservation allows pairs of short scalar modes with nearly opposite momenta to source long tensor modes, $k\ll\Lambda$. In this limit, we can account for the nonlinear contribution by coarse-graining the scalar source above the scale $\Lambda$:
\begin{equation}
\label{eq:split}
\mathcal S
=
16\pi G\left(\Pi^{\rm TT}_{\rm L}({q< \Lambda})+\Pi^{\rm TT}_{\rm NL}({q > \Lambda})\right).
\end{equation}
Here, $\Pi^{\rm TT}_{\rm L}({q< \Lambda})$ contains only modes below $\Lambda$ and $\Pi^{\rm TT}_{\rm NL}({q> \Lambda})$ is the effective comoving TT stress generated by the nonlinear short modes above $\Lambda$.
Long modes remain in the perturbative quadratic source, while short modes enter only through the effective stress.

For $k\ll\Lambda$ the short-distance source is local on the GW wavelength and admits an expansion in powers of $k/\Lambda$. Its leading stochastic contribution is $k$-independent white noise 
\begin{equation}
\label{eq:correlator}
\left\langle
\Pi_{\rm NL}^{\rm TT}(\mathbf k,\eta_1)
\Pi_{\rm NL}^{\rm TT}(\mathbf k',\eta_2)
\right\rangle
=(2\pi)^3\delta(\mathbf k+\mathbf k')\left[P_\Lambda^{\rm NL}(\eta_1,\eta_2)
+\mathcal O\!\left(\frac{k^2}{\Lambda^2}\right)\right].
\end{equation}
The tensor power then splits into a linear, a nonlinear and a cross contribution. The linear SIGW piece is computed from $\mathcal S^{(2)}[\Phi_{<\Lambda}]$, while the purely nonlinear contribution follows from Eq.~\eqref{eq:PhSIGW},
\begin{equation}
\label{eq:PhNL}
P_h^{\rm NL}(k,\eta)
=(16\pi \,G)^2
\int^\eta\!\td\eta_1\int^\eta\!\td\eta_2\,
\frac{a(\eta_1)\,a(\eta_2)}{a^2(\eta)}\,
G_k(\eta,\eta_1)G_k(\eta,\eta_2)
P_\Lambda^{\rm NL}(\eta_1,\eta_2).
\end{equation}
The cross term contains one insertion of $\Pi_{\rm L}^{\rm TT}$ and one insertion of $\Pi_{\rm NL}^{\rm TT}$. For Gaussian initial conditions, long and short modes are statistically independent at leading order, so the cross term is suppressed and we neglect it.

The quadrupole calculation used in the main text is the long-wavelength limit of the effective source.  For localized collapsing objects of physical size $R\ll a/k$ (equivalently $q\gg k$), each object $\alpha$ thus contributes its quadrupole with a phase set by its comoving position $\mathbf x_\alpha$,
\begin{equation}
\label{eq:quadsource}
\Pi_{\rm NL}^{\rm TT}(\mathbf k,\eta)
\simeq
\frac{1}{2a}\,\Lambda_{ij,lm}(\hat{\mathbf k})
\sum_\alpha e^{-i\mathbf k\cdot\mathbf x_\alpha}\,\ddot Q^{(\alpha)}_{lm}(\eta),
\qquad k\ll q,
\end{equation}
where $\ddot Q^{(\alpha)}_{lm}$ is the second cosmic-time derivative of the physical mass quadrupole of object $\alpha$, and $\Lambda_{ij,lm}$ projects onto the part traceless transverse to $\hat{\mathbf k}$. The factor $1/a$ combines the conversion from physical to comoving volume, $a^{-3}$, with $\Pi=a^2\Pi_{\rm phys}$. Since the objects are randomly positioned and oriented, all terms with $\alpha\neq\beta$ average to zero in the two-point correlator, which reduces to a single incoherent sum over halos
\begin{equation}
\label{eq:shot}
P_\Lambda^{\rm NL}(\eta_1,\eta_2)
\simeq
\frac{1}{4\,a(\eta_1)\,a(\eta_2)}
\int\!\td\ln q\;n_q\,
\left\langle \ddot{Q}_{ij}(q,\eta_1)\ddot{Q}_{ij}(q,\eta_2)\right\rangle,
\end{equation}
where $n_q$ is the comoving number density of objects per logarithmic scale. The expression is therefore linear in the number density $n_q$ and yields a single power of $(\Hrh/\kc)^3$ (see Eq.~\eqref{eq:OmegaLF}). Inserted into Eq.~\eqref{eq:PhNL}, the scale factors at emission cancel,
\begin{equation}
\label{eq:PhNLquad}
P_h^{\rm NL}(k,\eta)
\simeq\left(\frac{8\pi\, G}{a(\eta)}\right)^2
\int\!\td\ln q\;n_q
\int^\eta\!\td\eta_1\int^\eta\!\td\eta_2\,
G_k(\eta,\eta_1)G_k(\eta,\eta_2)
\left\langle \ddot{Q}_{ij}(q,\eta_1)\ddot{Q}_{ij}(q,\eta_2)\right\rangle,
\end{equation}
so the GW amplitude is set by the physical quadrupoles and the comoving number of objects, and afterwards redshifts as $1/a$.
\section{Matching at the nonlinear scale}
\noindent
The natural scale at which to match the perturbative scalar-induced description to the effective nonlinear source is the structures scale $k_{\rm NL}$ once it turn nonlinear at $\eta_{\rm NL}$,
\begin{equation}
\Lambda\simeq k_{\rm NL},\qquad \delta_{\rm L}(k_{\rm NL},\eta_{\rm NL})\simeq1 .
\end{equation}
From the perturbative side, Poisson's and Euler's equations tie both potential gradients and velocities to the density contrast. Both terms of the comoving scalar-induced stress, Eq.~\eqref{eq:waveeq}, then scale as
\begin{equation}
\Pi^{\rm TT}_{\rm L}\sim a^2\rho\,v^2,\qquad v\sim\frac{\mathcal H}{k_{\rm NL}}\,\delta .
\end{equation}
From the nonlinear side, using $M\simeq\tfrac{4\pi}{3}\rho\,R^3$ with $R\sim a/k_{\rm NL}$, one obtains
\begin{equation}
v_{\rm NL}^2\sim\frac{GM}{R}\sim H^2_{c}R^2\sim\left(\frac{\mathcal H_c}{k_{\rm NL}}\right)^2 .
\end{equation}
The same can be obtained by imposing decoupling from the Hubble flow. There, velocities from cosmic expansion and gravitational collapse cancel exactly and give the same scaling. At $\eta_{\rm NL}$, where $\delta\simeq1$, the two velocities coincide, and both descriptions yield the same stress,
\begin{equation}
\label{eq:PilinNLmatch}
\Pi^{\rm TT}_{\rm L}(k_{\rm NL})\simeq\Pi^{\rm TT}_{\rm NL}(k_{\rm NL})\sim a^2\rho\,\left(\frac{\mathcal H_{\rm NL}}{k_{\rm NL}}\right)^2.
\end{equation}

\section{SIGW}

\subsection{Monochromatic power spectrum}
\label{app:mono}

\label{app:mono-nonlinear-cutoff}
\noindent The monochromatic curvature power spectrum is parameterized as
\begin{equation}
    {\cal P}_{\mathcal R}(k)
    =
    \AR\,
    \delta\!\left(\ln\frac{k}{k_\star}\right),
\end{equation}
and we define the dimensionless time variable $x\equiv k\eta$. Reheating then corresponds to $x_{\rm R}=k\eta_{\rm R}$.
The scalar source is cut off once the peak mode becomes nonlinear.  We define
$\eta_{\rm NL}$ by
\begin{equation}
\label{eq:NL_mono_def}
    \delta_{\rm L}(k_\star,\eta_{\rm NL})\equiv1 .
\end{equation}
During eMD the linear density contrast grows as $\delta\propto a\propto\eta^2$ and reads (see Eq.~\eqref{eq:delta_poisson})
\begin{equation}
    \delta_{\rm L}(k_\star,\eta)\simeq\frac{1}{10}\left(k_\star\eta\right)^2\left(\frac{10}{9}T_\Phi(k_\star)\right)\AR^{1/2},
\end{equation}
where $T_\Phi\to 9/10$ on superhorizon scales across the RD-to-MD transition. Using Eq.~\eqref{eq:NL_mono_def}, we find
\begin{equation}
    x_{\rm NL}
    \equiv
    k\eta_{\rm NL}
    =
    \frac{k}{k_\star}
    \sqrt{10}\,
    \left(\frac{10}{9}T_\Phi(k_\star)\right)^{-1/2}
    \AR^{-1/4}.
\end{equation}
The eMD kernel is therefore not integrated up to $x_{\rm R}$, but only up to $x_{\rm UV}\equiv\min\left[x_{\rm R},x_{\rm NL}\right]$. In general the source switches off as soon as either scalar mode becomes nonlinear, i.e. $x_{\rm UV}\equiv\min\left[x_{\rm R},\,k\eta_{\rm NL}(uk),\,k\eta_{\rm NL}(vk)\right]$, where $\eta_{\rm NL}(q)$ is defined by $\delta_L(q,\eta_{\rm NL}(q))=1$ and $u,v$ are the integration variables of Eq.~\eqref{eq:Omega_eMD_schematic}. For the monochromatic spectrum $u=v=k_\star/k$, so both scalar modes have momentum $k_\star$ and $x_{\rm UV}=\min\left[x_{\rm R},\,k\eta_{\rm NL}\right]$ with $\eta_{\rm NL}\equiv\eta_{\rm NL}(k_\star)$. We denote the corresponding kernel by
\begin{equation}
    I_{\rm L}(\eta_{\rm R})
    =
    \int_0^{\eta_{\rm UV}}
    {\rm d}\bar \eta\,\,\frac{a(\bar \eta)}{a(\eta_{\rm R})}\,k^2G_k(\eta_{\rm R},\bar\eta)
    {\cal S}^{(2)}[\Phi_{\rm L}],
\end{equation}
and
\begin{equation}
\mathcal{S}^{(2)}_{\rm MD}(v,u,\bar x)=\frac{6}{5}
\Big[\Phi_v\Phi_u+\frac{\bar x}{5}\big(\Phi_v'\Phi_u+\Phi_v\Phi_u'\big)+\frac{\bar x^{2}}{10}\,\Phi_v'\Phi_u'\Big],
\end{equation}
with $\Phi_{u}\equiv\Phi(u\bar x)$ and ${}'\equiv\partial_{\bar x}$.
In the linear regime, the eMD source is constant ($\Phi'=0$). For tensor modes well inside the horizon at reheating, $x_{\rm R}\gg1$, the MD Green's function~\cite{Kohri:2018awv} gives after oscillation averaging
\begin{equation}
\begin{split}
    \overline{I_{\rm L}^2(\eta_{\rm R})}
    \simeq
    \frac{18}{25x_{\rm R}^4}
    \bigg[
    &18+3x_{\rm UV}^2+x_{\rm UV}^4
    +6(-3+x_{\rm UV}^2)\cos x_{\rm UV}
    -18x_{\rm UV}\sin x_{\rm UV}
    \bigg].
\end{split}
\end{equation}
The prefactor reduces to $x_{\rm R}^{-4}$ for modes deep inside the matter era. For $x_{\rm R}\lesssim1$ the tensor mode is still superhorizon at reheating. We then match the tensor modes $h$ and $h'$ onto the free RD solutions following the approach of Refs.~\cite{Inomata:2019zqy,Gouttenoire:2026pmp}.
Close to the endpoints $x_{\rm NL}(k_\star)$ and $x_{\rm R}$ this reduces to
\begin{equation}
\label{eq:analytics-kernel}
    \overline{I_{\rm L}^2(\eta_{\rm R})}
    \simeq\begin{cases}
    \frac{18}{25}\times\left(\frac{x_{\rm UV}}{x_{\rm R}}\right)^4&k\gtrsim0.5k_{\star}\AR^{1/4},\\[4pt]
    \frac{9}{50}\times \left(\frac{x_{\rm UV}}{x_{\rm R}}\right)^4 &\krh\lesssim k\lesssim0.5k_{\star}\AR^{1/4},\\[4pt]
    0.08\times x_{\rm R}^2\times \left(\frac{x_{\rm UV}}{x_{\rm R}}\right)^4 &k\lesssim \krh.
    \end{cases}
\end{equation}
The factor $\left({x_{\rm NL}}/{x_{\rm R}}\right)^4\simeq a(\eta_{\rm NL})^2/a(\eta_{\rm R})^2$ is just the free propagation of the tensor mode after the source has switched off. For $x_{\rm UV}=x_{\rm R}$, $\overline{I_{\rm L}^2}(x_{\rm R},x_{\rm R})=18/25$ and reduces to the standard result~\cite{Kohri:2018awv}. At reheating the GW spectrum reads
\begin{equation}
    \Ogw(k,\eta_{\rm R})
    =
    \frac{1}{6}\AR^2
    \left(\frac{k_\star}{\Hrh}\right)^2
    \overline{I^2}(x_{\rm R},x_{\rm UV})
    \left[
        1-\left(\frac{k}{2k_\star}\right)^2
    \right]^2
    \Theta(2k_\star-k).
\end{equation}
For $x_{\rm UV}=x_{\rm R}$, the kernel has no additional $\AR$-dependence and $\Ogw^{\rm peak}\propto \AR^2$.
Instead, if the source becomes nonlinear first, $x_{\rm UV}=x_{\rm NL}$, the scaling changes to
\begin{equation}
    \Ogw^{\rm peak}
    \propto
    \AR^2 x_{\rm NL}^4\propto\AR^2\eta_{\rm NL}^4
    \propto
    \AR.
\end{equation}
We note that a monochromatic spectrum does not develop a causal tail $\Omega_{\rm GW}\propto k^3$ for $k<\krh$ but scales as $k^2$. In real space a monochromatic power spectrum is flat, so sources are present on all scales and the sourcing is never cut off at a scale beyond which a causal (white-noise) tail would appear.

\noindent We now extend the linear treatment with non-linear transfer functions beyond the linear cutoff 
\begin{equation}
    I_{\rm NL}(\eta_{\rm R})
    =
    \int_{\eta_{\rm NL}}^{\eta_{\rm R}}
     {\rm d}\bar \eta\,\,\frac{a(\bar \eta)}{a(\eta_{\rm R})}\,k^2 G_k(\eta_{\rm R},\bar \eta)
    {\cal S}^{(2)}[\Phi_{\rm NL}],
\end{equation}
using $T_{\rm NL}=(\eta_{\rm NL}/\eta)^2$ and $\bar x\Phi'(\bar x)=-2\Phi(\bar x)$. The source therefore becomes 
\begin{equation}
\mathcal{S}^{(2)}_{\rm MD}(v,u,\bar x)=\frac{18}{25}
\Phi_v\Phi_u.
\end{equation}
Up to the global prefactor $6/5\rightarrow18/25$ rescaling from the derivative terms, we find exactly the same asymptotics as in the linear case (see Eq.~\eqref{eq:analytics-kernel}). This means, including the non-linear contributions to the SIGW signal 
\begin{align}
\label{eq:non-linear-kernel-mono}
I(\eta_{\rm R})\equiv I_{\rm L}(\eta_{\rm R})+I_{\rm NL}(\eta_{\rm R})
=\left(\int_0^{\eta_{\rm c}}+\int_{\eta_{\rm c}}^{\eta_{\rm R}}\right){\rm d}\bar \eta\, \frac{a(\bar \eta)}{a(\eta_{\rm R})}k^2G_k(\eta_{\rm R},\bar\eta)\;{\cal S}^{(2)}[\Phi_{\rm eff}]\,,
\end{align}
and $\overline{I^2}= \overline{(I_{\rm L}+I_{\rm NL})^2}$ does not change any scalings. Curiously,  the two contribution interfere constructively (destructively) in the IR (UV), yielding 
\begin{equation}
\label{eq:analytics-kernel-full}
    \overline{I^2(\eta_{\rm R})}
    \simeq\begin{cases}
    \frac{72}{625}\times\left(\frac{x_{\rm UV}}{x_{\rm R}}\right)^4&k\gtrsim0.5k_{\star}\AR^{1/4},\\[4pt]
    \frac{288}{625}\times \left(\frac{x_{\rm UV}}{x_{\rm R}}\right)^4 &\krh\lesssim k\lesssim0.5k_{\star}\AR^{1/4},\\[4pt]
    0.2\times x_{\rm R}^2\times \left(\frac{x_{\rm UV}}{x_{\rm R}}\right)^4 &k\lesssim \krh.
    \end{cases}
\end{equation}
The transition happens around $k\simeq0.5k_{\star}\AR^{1/4}$.

\begin{figure}
    \centering
\includegraphics[width=0.49\linewidth]{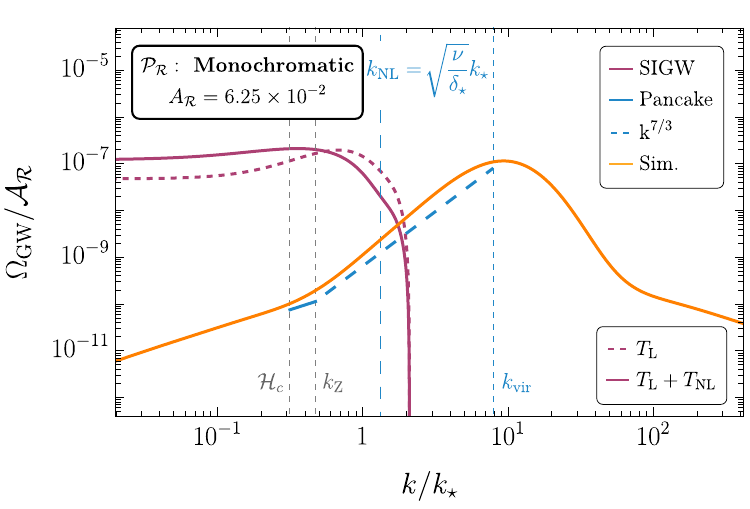}
\includegraphics[width=0.49\linewidth]{MonoNL001.pdf}
    \caption{\it The bridge for a monochromatic spectrum. The linear SIGW spectrum is shown in magenta. The pancake and halo collapse estimate (blue) and the nonlinear simulation (orange) extend the SIGW spectrum beyond $k>k_\star$. All three contributions exhibit the same scaling, $\Ogw\propto\AR$, when expressed in terms of $k/k_\star$, and are shown for two amplitudes, $\hat\sigma=(0.1,0.01)$ (left, right).}
    \label{fig:Mono}
\end{figure}

\subsection{Scale-invariant power spectrum}
\label{app:SI_SIGW}
\noindent
For a scale invariant power spectrum, the SIGW spectrum reads
\begin{align}
\Omega_{\rm SIGW}(k)=\frac{\AR^2}{6}\left(\frac{k}{\Hrh}\right)^{2}\!\int_0^\infty\!\!{\rm d}v\!\int_{|1-v|}^{1+v}\!\!{\rm d}u\,\mathcal K(u,v)\,\overline{I^2(u,v)}\quad{\rm  with} \quad \mathcal{K}(u,v)= \left(\frac{4v^2 - (1+v^2-u^2)^2}{4uv}\right)^2\!\!.
\end{align}
For adiabatic initial conditions the linear part can be written as~\cite{Gouttenoire:2026pem,Gouttenoire:2026pmp}
\begin{equation}
\Omega_{\rm SIGW}(k)
\simeq
\frac{16}{125}\,
\AR^2\,
\left(\frac{k}{\mathcal H}\right)^2
\frac{k_{\rm UV}}{k} R(k).
\label{eq:emd_ad_estimate}
\end{equation}
Here $R$ denotes the transfer from the pure-MD kernel to the chosen reheating prescription. With $x_{\rm R}\equiv k/\mathcal H_{\rm R}$, the IR and UV limits for gradual reheating are~\cite{Gouttenoire:2026pmp} (similar expressions for instantaneous and PBH reheating can be found in the same paper)
\begin{equation}
 R_{\rm IR}(k)
\simeq
 1.8\times 10^{-2}\,x_{\rm R}^2,\qquad  {\rm and } \qquad  R_{\rm UV}(k)
\simeq
\frac{9}{4}\,x_{\rm R}^{-4}. 
\end{equation}
For the nonlinear contribution we change variables to $t=u+v-1\in[0,\infty)$ and $s=u-v\in[-1,1]$, with ${\rm d}u\, {\rm d}v=\tfrac12\,{\rm d}t\,{\rm d}s$. The kernel becomes
\begin{equation}
\mathcal K(t,s)=\frac{t^2(t+2)^2(1-s^2)^2}{\big[(t+1)^2-s^2\big]^2}.
\end{equation}
The full kernel $\overline{I^2}$ (see Eq.~\eqref{eq:non-linear-kernel-mono} and Eq.~\eqref{eq:analytics-kernel-full}) depends only on $\max(u,v)=(t+|s|+1)/2$ and  the integrand is even in $s$. We restrict to $s\ge0$, where $\max(u,v)=u$, and obtain
\begin{equation}
\Ogw=\frac{\AR^2}{6}\left(\frac{k}{\Hrh}\right)^{2}\!\int_0^\infty\!\!dt\!\int_0^1\!\!ds\,\mathcal K(s,t)\,\overline{I^2(s,t)}.
\label{eq:Omega_ts}
\end{equation}
The boundary between the linear and nonlinear regime lays at $t+s=\gamma$, with $\gamma\equiv2\kappa-1$ and $\kappa\equiv k_{\rm NL}(\eta_{\rm R})/k$. Modes are linear below it and collapsed above it. For $\kappa\ge1$ the linear region is  $t<\gamma-1$ with $s\in[0,1]$ and $\gamma-1<t<\gamma$ with $s<\gamma-t$. For $\tfrac12<\kappa<1$ only $t<\gamma$, $s<\gamma-t$ remains. For $\kappa\le\tfrac12$ there is no integration domain and every mode has collapsed. In the nonlinear regime, we have the additional factor
\begin{equation}
\overline{I^2(s,t)}= \frac{288}{625}\left(\frac{x_{\rm NL}}{x_{\rm R}}\right)^4=\frac{288}{625}\left(\frac{2\kappa}{t+s+1}\right)^4\le1.
\end{equation}
Here, we only used the IR (constructive interference) branch of the full kernel in Eq.~\eqref{eq:analytics-kernel-full} for a conservative estimate. Using the full kernel results at most in a constant reduction of order $1/4$ for $k>k_{\rm NL}$, where the signal is already dominated by the collapse contribution.

\clearpage

\section{GWs from nonlinear collapse}
\label{app:LFtail}

\subsection{Zel'dovich approximation}
\label{app:zeldovich}
\noindent
We estimate the IR GW tail from the initial stages of collapse within the
Zel'dovich approximation. This long-wavelength regime is therefore insensitive to the final-collapse dynamics and is hence universal. A single collapsing patch radiates according to Eq.~\eqref{eq:quad_main}.
For a Zel'dovich ellipsoid, the quadrupole moment reads~\cite{Dalianis:2020gup}
\begin{equation}
\label{eq:Q6}
\omega^6\sum_{ij}\big|\widetilde Q_{ij}(\omega)\big|^2
=\frac{M^2}{54\pi^2}\left(\frac{t_q}{t_{\rm TA}}\right)^{4/3}
\mathcal A(\alpha,\beta,\gamma)\,\big|\mathcal B(\omega)\big|^2.
\end{equation}
Here, $t_{\rm TA}\equiv 2^{-3/2} t_{\rm c}$ denotes the turnaround time and $t_q$ horizon-entry time. The geometry of a given ellipsoid enters through the deformation eigenvalues $\alpha\geq\beta\geq\gamma$ via
\begin{equation}
\label{eq:AZA}
\mathcal A(\alpha,\beta,\gamma)
\equiv 1+\left(\frac{\beta}{\alpha}\right)^{4}+\left(\frac{\gamma}{\alpha}\right)^{4}
-\left(\frac{\gamma}{\alpha}\right)^{2}
-\left(\frac{\beta}{\alpha}\right)^{2}\left[1+\left(\frac{\gamma}{\alpha}\right)^{2}\right].
\end{equation}
The spectra shape is encoded in 
\begin{equation}
    \mathcal B(\omega)
\equiv\mathrm{Ei}\!\left[\frac13,i\omega t_{\rm TA}\right]
-2\,\mathrm{Ei}\!\left[\frac13,i\omega t_c\right]\xrightarrow[\omega t_c\ll1]{}\frac{3}{2}+\mathcal O(\omega)
\end{equation}
In the IR tail, $\omega t_c\ll1$, we use
$\mathrm{Ei}\left[\tfrac13,z\right]=\Gamma\left(\tfrac23\right)\,z^{-2/3}-\tfrac32+\mathcal O(z)$. Using
$\left(t_q/t_{\rm TA}\right)^{4/3}=\hat\sigma^2(t_q)\,\left[\,2\alpha/(\alpha+\beta+\gamma)\,\right]^{2}$, the single-patch spectrum is linear in frequency,
\begin{equation}
\label{eq:single-panc}
\frac{\td E_{\rm GW}^{\rm panc}}{\td\ln\omega}
=\frac{GM^2}{30\pi}\,\hat\sigma^2(t_q)\,\omega\,
\mathcal D_{\rm panc}(\alpha,\beta,\gamma)+\mathcal O(\omega^3),
\end{equation}
with the dimensionless shape function (and $s\equiv(\alpha+\beta+\gamma)/\alpha$)
\begin{equation}
\label{eq:KZA}
\mathcal D_{\rm panc}(\alpha,\beta,\gamma)
=\left(\frac{2\alpha}{\alpha+\beta+\gamma}\right)^{2}
\mathcal A(\alpha,\beta,\gamma)=\left(\frac{2}{s}\right)^2\mathcal A(\alpha,\beta,\gamma).
\end{equation}

\subsection{Collapse Signal}
\noindent
Beyond the initial collapse and the pancake approximation, the evolution of the major axis and the quadrupole tensor are described by the non-linear collapse dynamics. We assume a simple power law for the collapsing major axis before the dynamical timescale $t_{\rm d}$. 
\begin{equation}
\label{eq:rp}
r(t)\propto (t_{\rm d}-t)^{p_{\rm d}}.
\end{equation}
The mass quadrupole is quadratic in the axis lengths,
$Q_{ij}\sim M\,r_i r_j$ and gives
\begin{equation}
\label{eq:Qp}
Q_{ij}(t)\propto (t_{\rm d}-t)^{2p_{\rm d}}
\end{equation}
so the radiating source $\dddot Q_{ij}\propto(t_{\rm d}-t)^{2p_{\rm d}-3}$. Writing the emitted spectrum as
\begin{equation}
\label{eq:master}
\frac{\td E_{\rm GW}}{\td\ln\omega}
\propto\omega^{7}\sum_{ij}\big|\tilde Q_{ij}(\omega)\big|^{2}
=\omega\sum_{ij}\big|\widetilde{\dddot Q}_{ij}(\omega)\big|^{2}.
\end{equation}
Defining $\tau\equiv t_{\rm d}-t$ and assuming $\omega\Delta t\gg1$
($\Delta t\equiv t_{\rm d}-t_{\rm TA}$) we obtain
\begin{equation}
\label{eq:erdelyi}
\widetilde{\dddot Q}_{ij}(\omega)\propto \int_0^{\infty}\!\td\tau\;\tau^{2p_{\rm d}-3}\,e^{-i\omega\tau}
=\Gamma(2p_{\rm d}-2)\,(i\omega)^{\,2-2p_{\rm d}}.
\end{equation}
The condition $\omega\Delta t\gg1$ therefore selects exactly the nonlinear branch, $k\gtrsim k_{\rm Z}$. At these frequencies the GWs resolve the violent final collapse, up to virialization scale $k_{\rm vir}$, whereas modes with $\omega\Delta t\lesssim1$ cannot resolve it and reduce to the universal pancake tail. In this nonlinear regime, we thus find
\begin{equation}
\label{eq:slope}
\frac{\td E_{\rm GW}^{\rm coll}}{\td\ln\omega}\propto\omega^{\,5-4p_{\rm d}}.
\end{equation}
Assuming a smooth evolution of the collapsing patches between turnaround and virialization implies a smooth GW spectrum and a matching amplitude with the pancake contribution at $k_{\rm Z}$.

In passing, we clarify that our choice of $\rho\propto r^{-\lambda}$ with $\lambda\sim 9/4$ is based on the profile of young NFW halos \cite{Navarro:1996gj,Zhao:2008wd}, which in general leads to $\lambda=3 - 2/(1 + c (r/R_{\rm vir}))$. For $c\approx4$ and $r_s\lesssim r<R_{\rm vir}$, this yields $2<\lambda<2.6$. Thus, although the exact $\lambda=9/4$ slope of self-similar collapse \cite{Fillmore:1984wk,Bertschinger:1985pd,Vogelsberger:2010eh} is not realized for Gaussian initial conditions \cite{Delos:2017thv}, the outer profile of young halos effectively has a slope around $\lambda\sim 9/4$. Therefore, as a first approximation, we consider that $p_d=2/\lambda\sim 8/9$ in Eq.~\eqref{eq:slope}, although a more accurate calculation is expected to yield a smooth turnover.

\subsection{Spectrum at reheating}
\noindent The relative GW energy density at reheating is defined as
\begin{equation}
    \Omega_{\rm GW}(\omega)\equiv\frac{1}{\rho_{\rm R}}\,\frac{\td\rho_{\rm GW}(\eta_{\rm R})}{\td\ln \omega}.
\end{equation}
Assuming as single characteristic structure size $R_c$ with corresponding physical volume $V_{\rm c}$, the mass of structure associated with such a collapsing patch reads $M\equiv\rho_{\rm R}V_c$. This gives the physical number density of GW sources from such collapsing structures $n_{c,\rm R}\equiv\rho_{\rm R}/M$. Multiplying Eq.~\eqref{eq:single-panc} by this density and averaging over pancake shapes,
\begin{equation}
\label{eq:OmegaLFapp}
\Omega_{\rm GW}^{\rm panc}(k)
=\frac{\AR}{375\pi}\,\left(\frac{\krh}{\kc}\right)^{3}\,\frac{k}{\cH_{\rm R}}\,
\mathcal I_{\rm panc},
\end{equation}
where we used $GM\Hrh=\tfrac12(\krh/\kc)^{3}$. This gives
Eq.~\eqref{eq:OmegaLF} from the main text, along with the shape average
\begin{equation}
\label{eq:Ipanc}
\mathcal I_{\rm panc}
=\int_{\rm panc}\!\td\alpha\,\td\beta\,\td\gamma\;
\mathcal F(\alpha,\beta,\gamma)\,\mathcal D_{\rm panc}(\alpha,\beta,\gamma)\,
\Theta(t_{\rm R}-t_c).
\end{equation}
Here, $\mathcal F$ denotes the pancake shape distribution. The tail is linear in frequency and its amplitude set
by $\hat\sigma$, the characteristic collapse scale $\kc$, and the shape average
$\mathcal I_{\rm panc}$. In the collapse region, we instead find
\begin{equation}
    \qquad
\Ogw^{\rm coll}(k)\propto k^{\,5-4p_{\rm d}}.
\end{equation}

\subsection{Shape statistics}
\noindent The statistics of the collapsing population is encoded in $\mathcal F$. With  $\mathcal K=(2/s)^{2}\mathcal A$ and $\mathcal A\simeq\mathcal O(1)$ over the pancake region, the shape average is dominated by $\td s/s^{2}$ at the lower boundary. Assuming a $\sigma$-independent boundary $s>s_0$, gives $\mathcal I_{\rm panc}\simeq\mathcal O(1)/s_0$. Two description are commonly used for the distribution of the collapsing patches:
\begin{itemize}[leftmargin=3cm, labelsep=0.4cm]
    \item[\it Doroshkevich:]
    The ordered eigenvalues of the deformation tensor of a Gaussian field follow~\cite{Doroshkevich:1970,Dalianis:2020gup}
    \begin{equation}
    \label{eq:Dor}
    \hspace{4cm}\mathcal F_{\rm D}
    =\frac{3375}{8\sqrt5\,\pi\,\hat\sigma^{6}}\,
    (\alpha-\beta)(\beta-\gamma)(\alpha-\gamma)\,
    e^{-\frac{3}{\hat\sigma^{2}}\left((\alpha^{2}+\beta^{2}+\gamma^{2})+\frac12(\alpha\beta+\beta\gamma+\gamma\alpha)\right)}.
    \end{equation}
    This assumes collapse along $\alpha>0$, but allows for saddle configurations ($\gamma<0$) that never virialize but still collapse along the overdense directions and radiate GWs.

    \item[\it Peak theory:]
    Restricting instead to true density maxima~\cite{Bardeen:1985tr} retains only genuinely collapsing peaks and discards the aforementioned saddle configurations. Peak theory therefore effectively differs in the $s_0$ normalization compared to Doroshkevich statistics, while sharing the scaling with $\hat\sigma$.
\end{itemize}
This estimate excludes strongly anisotropic configurations with $s\ll1$. While genuine overdense peaks have all rates positive and $1<s\le3$, configurations with $s<1$ have $\beta+\gamma<0$ describe saddles. These collapse along at least one axis while expanding along another. Such saddles radiate strongly but never form halos~\cite{Doroshkevich:1970,Dalianis:2020gup}. We therefore impose a cutoff $s\ge s_0=\mathcal O(1)$ throughout, which removes the strongly anisotropic saddles. This is closer in spirit to peak theory~\cite{Bardeen:1985tr}, which counts only genuine maxima of the density field and likely gives a better description of the collapsing regions.

\section{Analytic GW templates}

\noindent
Here we summarize the GW templates a monochromatic (mono) and scale invariant (s.i.) power spectra. 
For a monochromatic mass spectrum, we find that the SIGWs are well described by the following analytical approximations:
\begin{align}
\label{eq:SIGWsmono}
    \Omega^{\rm mono}_{\rm SIGW}\approx \frac{12}{25}{\cal A}_{\cal R}\left(\frac{\cH_{\rm R}}{k_\star}\right)^2
    \begin{cases}
    \left({k}/{\cH_{\rm R}}\right)^2 &k<\cH_{\rm R}\\
    1 &\cH_{\rm R}<k<2k_\star\\
    \end{cases}
    \,,
\end{align}
and
\begin{align}
\label{eq:collmono}
    \Omega^{\rm mono}_{\rm GW,coll}\approx \frac{1}{125\sqrt{10}}\left(\frac{\cH_{\rm R}}{k_\star}\right)^2{\cal A}^{5/4}_{\cal R}    
    \begin{cases}
    {k}/{k_{\rm Z}}&{\cal H}_{\rm c}<k<k_{\rm Z}\\
    \left({k}/{k_{\rm Z}}\right)^{7/3} &k_{\rm Z}<k<k_{\rm vir}\\
     \end{cases}
     \,,
\end{align}
for the collapse dynamics. For the the scale invariant case, we find
\begin{align}
\label{eq:SIGWsi}
    \Omega^{\rm  s.i.}_{\rm SIGW}\approx 0.2\,{\cal A}_{\cal R}^{7/4}\frac{k}{\cH_{\rm R}}
    \begin{cases}
    \left({k}/{\cH_{\rm R}}\right)^2 &k<\cH_{\rm R}\\
    1 &\cH_{\rm R}<k<k_{\rm NL}\\
    (k_{\rm NL}/k)^2 &k>k_{\rm NL}
    \end{cases}\,,
\end{align}
where we used that $8/25\sqrt{2/5}\approx 0.2$. In the collapse regime, the continuous spectrum from the pancake, first and second infall read:
\begin{align}
\label{eq:collsi}
    \Omega^{\rm s.i.}_{\rm GW,coll}\approx \frac{1}{625\pi}\sqrt{\frac{2}{5}\left(\frac{\nu}{\delta_c}\right)^3}{\cal A}^{7/4}_{\cal R}    
    \begin{cases}
    {k}/{k_{\rm Z}}&{\cal H}_{\rm c}<k<k_{\rm Z}\\
    \left({k}/{k_{\rm Z}}\right)^{7/3} &k_{\rm Z}<k<k_{\rm vir}\\
    367\left({k}/{k_{\rm vir}}\right)^{13/9}& k_{\rm vir}<k<k_{\rm PC}\\
     \end{cases}\,,
\end{align}
where we used that $\left({k}_{\rm vir}/{k_{\rm Z}}\right)^{7/3}\approx (4\pi)^{7/3}\approx 367$.

\end{document}